\documentclass[sigconf]{acmart}
\usepackage{acmart-taps}
\AtBeginDocument{%
  }

\usepackage{booktabs}
\usepackage{array}
\usepackage{makecell}
\usepackage{xcolor}
\definecolor{mygray}{HTML}{E3E3E3}

\copyrightyear{2027}
\acmYear{2027}
\setcopyright{cc}
\setcctype{by}
\acmConference[CHI '27]{Proceedings of the 2027 CHI Conference on Human Factors in Computing Systems}{May 10--14, 2027}{Pittsburgh, PA, USA}
\acmBooktitle{Proceedings of the 2027 CHI Conference on Human Factors in Computing Systems (CHI '27), May 10--14, 2027, Pittsburgh, PA, USA}
\acmDOI{10.1145/3856830.3875911}
\acmISBN{979-8-4007-3071-9/2027/05}

\colorlet{shadecolor}{gray!15}
\usepackage{enumitem}
\usepackage{multirow}
\usepackage{colortbl}

\aptLtoXcmd{}{\usepackage{framed}}

\aptLtoXcmd{}{\renewenvironment{shaded}{%
  \setlength{\fboxsep}{6pt}%
  \setlength{\fboxrule}{0.5pt}%
  \MakeFramed{\advance\hsize-\width\FrameRestore}%
  \setlength{\parindent}{0pt}%
}{%
  \endMakeFramed
}}

\aptLtoXcmd{}{\renewenvironment{framed}{%
  \setlength{\fboxsep}{6pt}%
  \setlength{\fboxrule}{0.5pt}%
  \MakeFramed{\advance\hsize-\width\FrameRestore}%
  \setlength{\parindent}{0pt}%
}{%
  \endMakeFramed
}}

\begin{document}

\title{Spatial Life of Tropes: Embodying Narrative Meaning with Everyday Objects in Mixed Reality}

\settopmatter{authorsperrow=3}

\author{ChungHa Lee}
\authornote{Both authors contributed equally to this work.}
\affiliation{%
  \institution{Department of AI, Gwangju Institute of Science and Technology}
  \city{Gwangju}
  \country{Republic of Korea}
}
\email{chunghalee@gm.gist.ac.kr}

\author{JuChan Seo}
\authornotemark[1]
\affiliation{%
  \institution{Department of AI, Gwangju Institute of Science and Technology}
  \city{Gwangju}
  \country{Republic of Korea}
}
\email{juchanseo@gm.gist.ac.kr}

\author{DaeHo Lee}
\affiliation{%
  \institution{Department of AI, Gwangju Institute of Science and Technology}
  \city{Gwangju}
  \country{Republic of Korea}
}
\email{leedaeho@gm.gist.ac.kr}

\author{Ada Yi Zhao}
\affiliation{%
  \institution{University of Colorado Boulder}
  \city{Boulder}
  \state{Colorado}
  \country{USA}
}
\email{ada.zhao@colorado.edu}

\author{Ryo Suzuki}
\authornote{Corresponding authors.}
\affiliation{%
  \institution{University of Colorado Boulder}
  \city{Boulder}
  \state{Colorado}
  \country{USA}
}
\email{ryo.suzuki@colorado.edu}

\author{Jin-Hyuk Hong}
\authornotemark[2]
\affiliation{%
  \institution{Department of AI, Gwangju Institute of Science and Technology}
  \city{Gwangju}
  \country{Republic of Korea}
}
\email{jh7.hong@gist.ac.kr}

\renewcommand{\shortauthors}{Lee and Seo et al.}

\begin{abstract}
Understanding stories is an active, embodied process, yet how bodily actions can convey narrative meaning in Mixed Reality remains underexplored. To bridge this gap, we turn to tropes, narrative schemas whose meanings can be expressed through metaphorical actions. We introduce Spatial Metaphor Interaction, which embodies tropes in metaphorical actions on everyday objects. In a design workshop with storytelling experts (N=6), we derived six interaction types from representative tropes identified in prior work. We then implemented a system that grounds surrounding objects in 3D space and recognizes objects and gestures in real time. In a user study, 18 participants experienced stories as audiobooks. Compared with a baseline, Spatial Metaphor Interaction significantly enhanced narrative immersion and identification as the main character. A study with domain experts (N=10) suggested the scalability and potential across narrative media. Our findings show how trope-based metaphorical actions can help audiences actively engage with and inhabit the storyworld.
\end{abstract}



\begin{teaserfigure}
  \centering
  \includegraphics[width=.88\textwidth]{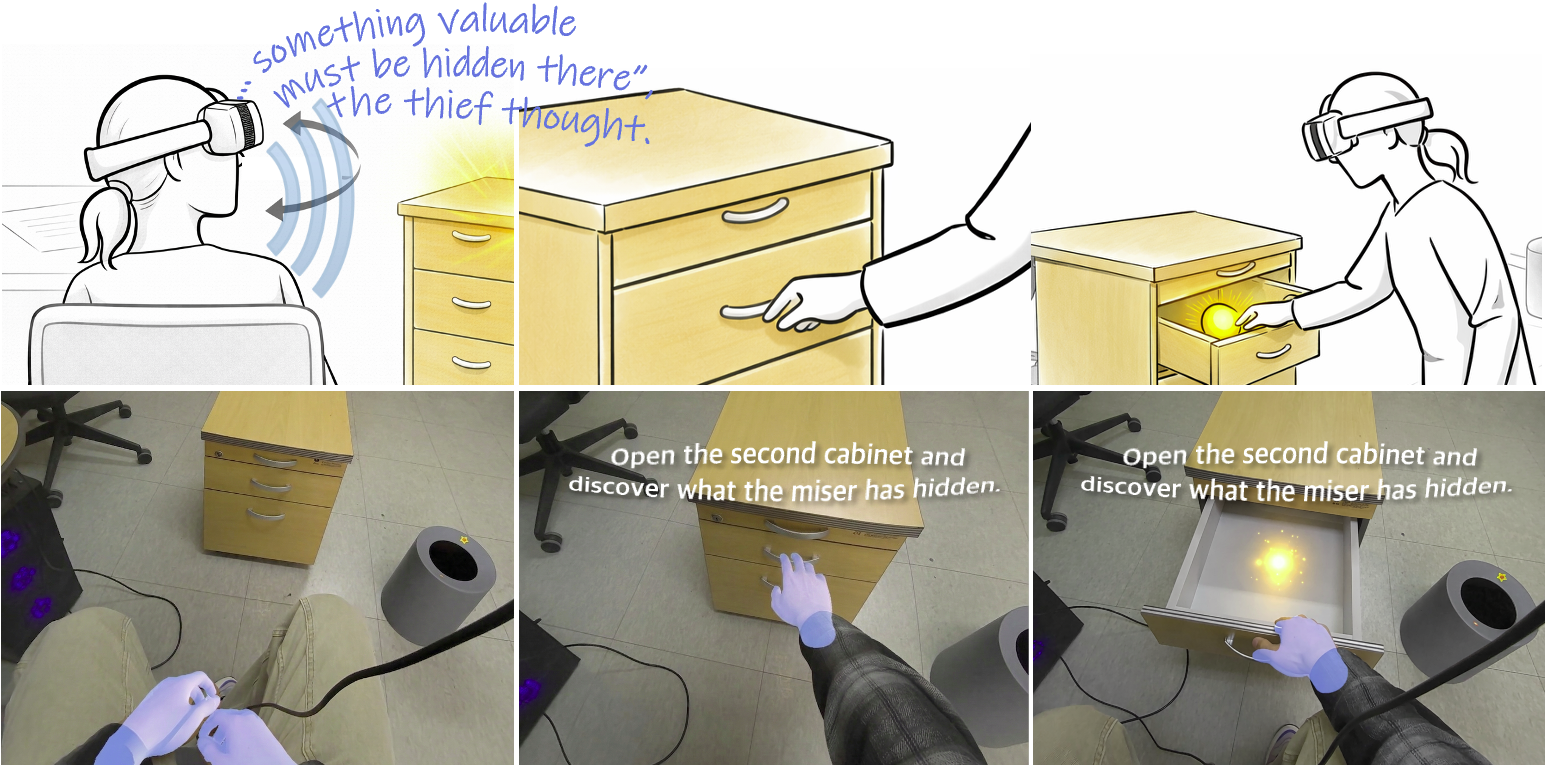}
    \caption{We propose Spatial Metaphor Interaction, an approach that enables users to experience narrative meaning through interactions with everyday objects in mixed reality. The approach can be applied to various forms of storytelling, such as audiobooks, films, and dramas. In this example, as the user hears a line from the audiobook suggesting that something valuable is hidden, they turn toward a cabinet, open it, and \textit{reveal what was hidden} in the story.}
    \Description{
    A mixed-reality storytelling interaction using everyday objects. The top illustration shows a user wearing a head-mounted display hearing an audio cue suggesting hidden value, then reaching toward a cabinet. The cabinet is highlighted, indicating a metaphorical link to the story. The bottom sequence shows first-person views of the user opening a real cabinet drawer; as it opens, a glowing virtual object appears inside, revealing what was hidden. The figure demonstrates how Spatial Metaphor Interaction connects narrative meaning to embodied actions with physical objects.
    }
  \label{fig:teaser}
\end{teaserfigure}

\maketitle

\section{Introduction}

Stories carry meanings that take bodily form: \textit{relationships break}, \textit{characters overcome obstacles}, and \textit{secrets come out}. Such expressions communicate abstract developments in a story through schematic structures grounded in bodily experience \cite{johnson2013body,kimmel2009analyzing}. During narrative comprehension, readers mentally simulate the actions and events described in a text \cite{ditman2010simulating}. People can even coherently imagine metaphorical actions that are physically impossible, such as \textit{grasping an idea}, \textit{chewing on an idea}, or \textit{coughing up a secret} \cite{gibbs2006imagining}. This connection between bodily structure and meaning also extends to physical action. Performing or imagining an action congruent with a metaphorical phrase can facilitate comprehension of that phrase \cite{wilson2007real}, while physically enacting story-relevant events can support narrative comprehension and memory \cite{glenberg2004activity}. These suggest that bodily action can shape how audiences understand and experience a story when the physical form of the action matches what the story conveys. Smooth comprehension can support narrative immersion \cite{busselle2008fictionality}, enjoyment \cite{green2004understanding}, emotional engagement \cite{busselle2009measuring}, and character closeness \cite{U2}. As active participation can strengthen these experiences \cite{green2014interactive}, enacting narrative meaning can offer a more direct way to become immersed in stories.

Mixed reality (MR) offers audiences an opportunity to experience these meanings through physical action. However, bodily actions often serve primarily as controls for accessing or advancing narrative content in prior MR storytelling systems. For example, users may touch or select surrounding objects to reveal parts of a narrative \cite{tanenbaum2010reading, zhou2004magic}, transition between scenes \cite{zhang2024jigsaw}, or complete tasks associated with a particular story context \cite{li2022interactive}. These interactions make users’ actions consequential by producing immediate and perceptible narrative responses. Despite the potential for bodily action to support narrative understanding when its form aligns with meaning \cite{wilson2007real,glenberg2004activity}, actions in these systems do not necessarily express the meaning of the narrative content they activate. Thus, the potential to design actions to have narrative meaning in MR remains underexplored.

Tropes are narrative units that shape meaning within a story, including character roles (\textit{e.g.}, \textit{“The Cassandra”}, a character whose true warnings are ignored, such as the scientist no one believes at the start of a disaster film) and story patterns (\textit{e.g.}, \textit{“You Can't Fight Fate”} where attempts to escape a destined outcome fail, as in the Final Destination series) \cite{S4}. By providing familiar patterns through which audiences can anticipate and interpret events, tropes can support narrative understanding and immersion \cite{I1}. Because tropes carry meanings organized through image-schematic structures \cite{kimmel2009analyzing}, they can be expressed through corresponding bodily actions. Thus, tropes can serve as design resources for connecting abstract narrative meanings with reusable forms of embodied interaction across stories. This raises a design question: \textit{How can trope-based bodily actions be systematically designed and applied across different stories?}

Building upon this, we propose \textbf{Spatial Metaphor Interaction}, a novel interaction design approach that reframes tropes as resources for designing embodied immersive narrative experiences in MR. It translates trope-level meanings into interactions with everyday objects in users’ surroundings, enabling users to experience narrative meaning through embodied interactions in space (Figure 1). To examine the design and effects, we investigate the following research questions:

\begin{itemize}
    \item \textbf{RQ 1:} What kinds of metaphorical interactions can represent tropes in MR?
    \item \textbf{RQ 2:} Does Spatial Metaphor Interaction enhance users’ immersive narrative experience?
    \item \textbf{RQ 3:} Can reasonable Spatial Metaphor Interaction be generated across diverse everyday objects and forms of storytelling?
\end{itemize}

Through a design workshop with storytelling experts, we identified six types of Spatial Metaphor Interaction—\textit{Revealing What Was Hidden, Eliciting Responses, Breaking the Expected Rule, Observing the Unease, Reinterpreting Meaning,} and \textit{Creating New Things}—that describe how trope meanings can be translated into embodied interactions with everyday objects in MR (\textbf{RQ 1}). Based on the interaction types, we developed the Spatial Metaphor Interaction system, which implements six types as embodied interactions. The system takes surrounding objects and a story as input, and executes corresponding embodied interactions grounded in spatial metaphors. To evaluate interaction types and our system, we conducted a user study with 18 participants across three conditions: Spatial Metaphor Interaction (\textit{SMI}); an MR condition in which participants used a virtual button to trigger the same story-related effects without trope-embodied actions (\textit{w/o Trope Mapping}); and an audiobook-only condition (\textit{Baseline}). Participants reported greater narrative immersion in the \textit{SMI} than in either comparison condition. They also identified more strongly with the main character than in the \textit{Baseline}, although we found no clear difference in identification between \textit{SMI} and \textit{w/o Trope Mapping} (\textbf{RQ 2}). These results suggest that embedding trope meanings in participants’ bodily actions helped them become more deeply absorbed in the narrative than triggering the same MR effects through button presses. In the expert study, our system-generated Spatial Metaphor Interaction plans received significantly higher preference rankings than expert-designed plans (\textbf{RQ 3}). Domain expert interviews revealed opportunities to extend our approach to diverse narrative content. Overall, our findings suggest that Spatial Metaphor Interaction is an effective design approach for embodying trope meanings in spatial interactions and enhancing immersive narrative experience.
\section{Related Works}
\subsection{Metaphors and Narrative Tropes}
As we understand a story, we mentally simulate the actions and events described in the text and organize them according to patterns of how events typically unfold \cite{ditman2010simulating}. Prior research suggests that even metaphorical expressions can be associated with congruent physical actions and that performing these actions can facilitate comprehension \cite{glenberg2004activity, gibbs2006imagining, wilson2007real}. For example, in the expression \textit{“grasp an idea”}, the word \textit{grasp} is a metaphor for \textit{understanding} rather than physically holding an object. However, performing a grasping action can help readers comprehend the expression, bodily structures providing a basis for understanding more abstract concepts metaphorically \cite{R5, pokojna2024language}. In addition, prior work shows that narrative elements and structures contribute to audience comprehension and immersion \cite{R4}, suggesting that embodying such metaphorical meanings can positively shape narrative experience. We use tropes, a concept from narrative theory, to bridge narrative meaning and embodied interaction. Tropes are recurring narrative representations and a component of story grammar \cite{I1}, and writers have widely used them as resources for story ideation and content creation \cite{R1, R2, R3}. Beyond supporting story construction, recurring narrative structures can also express metaphorical meanings grounded in spatial and embodied experience \cite{kimmel2012metaphor}. Accordingly, in this work, we use tropes as a design frame for translating narrative meanings into embodied interactions in MR. We explain the detailed theoretical grounding for SMI in Section ~\ref{sec:theoretical grounding}.

\subsection{Embodied Storytelling in MR}
MR offers distinctive opportunities for embodied storytelling by bringing users' physical surroundings, bodily actions, and virtual narrative responses into the same space. Prior work has explored this capacity across a spectrum ranging from situated narrative presentation to interactive story control. AudioXtend \cite{tan2024audioxtend} presents story-related visual elements around physical objects while users listen to an audiobook. Metabook \cite{I2} converts storybook elements into situated 3D content and allows readers to converse with an AI avatar. Other systems employ physical or AR interactions to access narrative content and regulate its progression. In Jigsaw \cite{zhang2024jigsaw}, spoken keywords and touches on AR objects trigger authored effects and transitions between scenes. Magic Story Cube \cite{zhou2004magic} plays successive segments of audio and 3D animation as users fold and unfold a tangible cube. Similarly, InSituTale \cite{takahira2025insitutale} maps manipulations of physical objects to visualization commands in augmented data storytelling. These systems spatially integrate narrative content into the user's environment, although they provide limited support for using bodily interactions with physical objects as part of the narrative experience.

A smaller body of work connects interaction more closely to narrative activities. Li et al. \cite{li2022interactive} allow users to participate as story characters by choosing where to stay and which virtual items to interact with, after which the system adapts subsequent character behaviors and event configurations. Reading Glove \cite{tanenbaum2010reading} shows that grasping and holding tagged objects reveals their recorded memories. These studies demonstrate that bodily interaction can acquire narrative significance through diegetic objects, character roles, and story-specific activities. Nevertheless, these works provide a limited account of how the physical form of a bodily action can express abstract narrative meaning and how such relationships can be systematically applied across different stories. Moreover, the narrative role of each action in these works is defined by the particular objects, offering limited guidance for designing interactions across different stories. Prior research has shown that everyday objects can be flexibly appropriated as physical resources for embodied interaction with virtual content \cite{hettiarachchi2016annexing, jain2023ubi, greenslade2023using, abtahi2019beyond, du2022opportunistic}, while leaving open how the embodied interaction expresses the narrative meaning. We extend MR storytelling research by building on existing approaches with interactions that allow users’ actions to express narrative meaning.

\subsection{Interactive Narrative Content}
Recent work has explored ways of transforming audiences from passive consumers into active participants in immersive narrative experiences. One prominent line of research focuses on choice-based and branching narratives, where users influence story progression through explicit decisions \cite{R6, R7}. These systems enable non-linear exploration and allow users to shape narrative outcomes. Interactive video narratives further extend this approach into audiovisual media, where viewers make decisions that alter the unfolding story \cite{R8}. Additionally, games that employ spatial storytelling are a form of participatory narrative in which users actively engage with story-driven environments through problem-solving (\textit{e.g.}, escape room games, alternate reality games). In these settings, narratives are embedded in the space, and users uncover story elements by interacting with objects, solving puzzles, and progressing through challenges \cite{R9, itenge2021virtually, shin2021user}. For instance, prior work further shows that narrative elements in escape room games can shape users’ experience, influencing engagement and interpretation \cite{R10}. However, narrative objects and interactions are typically designed for specific story contexts, limiting their applicability across narratives. Storycaster similarly incorporates physical surroundings and everyday objects into responsive, co-created stories through generative AI and projection mapping \cite{agarwal2026storycaster}, but users primarily shape its narrative through voice commands, and their physical actions on objects do not themselves convey narrative meaning. In contrast, SMI maps recurring narrative meanings onto embodied interactions with everyday objects, allowing audiences to physically participate in the narrative by enacting its meanings.
\section{Spatial Metaphor Interaction}
\begin{figure*}[!h]
  \includegraphics[width=.87\textwidth]{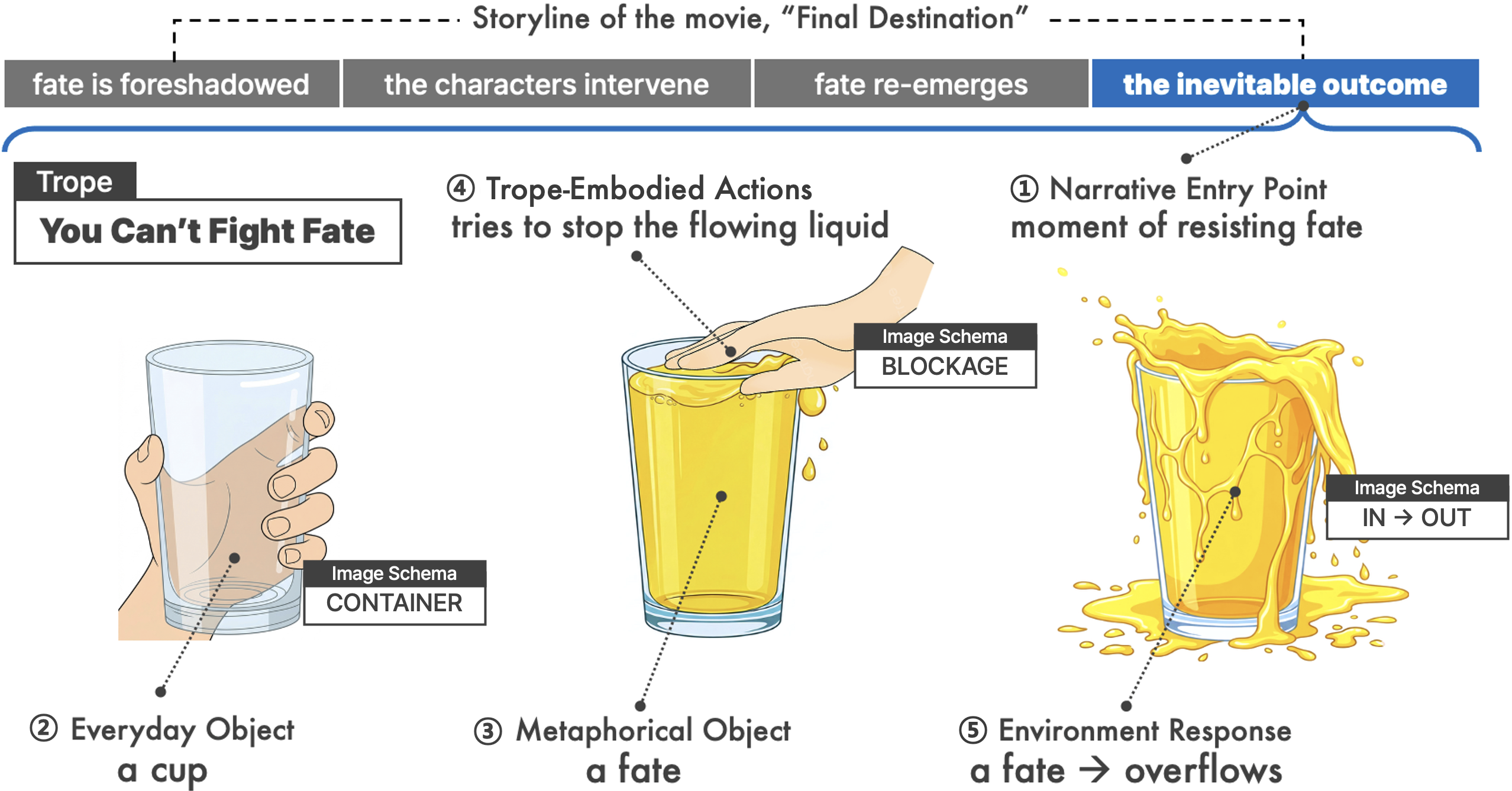}
    \caption{Example of a Spatial Metaphor Interaction representing the trope “You Can’t Fight Fate” in the movie \textit{Final Destination}. Following prior work on image schemas \cite{hurtienne2007image}, the cup serves as a \textit{CONTAINER} for liquid representing fate. Aligned with the narrative entry point, the user covers the opening by hand as the cup fills, enacting \textit{BLOCKAGE}. The liquid still overflows from \textit{IN} to \textit{OUT}, showing that the character cannot fight fate.}
    \Description{
    A diagram illustrating a Spatial Metaphor Interaction based on the trope “You Can’t Fight Fate” from Final Destination. A storyline bar at the top shows four stages: fate is foreshadowed, the characters intervene, fate re-emerges, and the inevitable outcome. Below it, three drawings map the narrative to interaction steps. First, a user holds a cup (everyday object), labeled with the image schema CONTAINER. Second, the cup is filled with a liquid representing fate (metaphorical object), and the user tries to stop it by covering the cup with a hand (trope-embodied action), labeled with the image schema BLOCKAGE. Third, the liquid overflows (environment response), labeled with the image schema IN to OUT, indicating the failure to stop fate. The interaction is aligned with the moment of resisting fate (narrative entry point), ultimately leading to an inevitable outcome.
    }
  \label{fig:concept}
\end{figure*}

Based on the theoretical grounding of embodied meaning-making through physical interaction, we propose \textbf{Spatial Metaphor Interaction}: an interaction concept that augments narrative experience in MR by linking trope meanings to interactions with everyday objects. See Figure~\ref{fig:concept} for an example of the concept.

\subsection{Theoretical Grounding and Concept}
\label{sec:theoretical grounding}

Beyond presence itself, tying an experience to narrative meaning can further support user engagement \cite{dow2007presence}. The concept of embodied metaphor provides a basis for understanding how spatial and bodily experience can structure abstract meaning \cite{bakker2012embodied}. Since tropes are recurring narrative patterns that help readers organize, anticipate, and interpret events within a story \cite{S3}, we link to prior work that similarly shows that recurring structures support the organization and interpretation of narrative events and story schemas \cite{mandler1977remembrance}.

Story schemas are cognitive structures that represent readers’ knowledge of how narratives are typically organized, including the causal relationships among characters’ goals, actions, and outcomes \cite{R5}. Kimmel argued that narrative structures can be organized through mappings and combinations of image schemas, such as \textit{CONTAINER}, \textit{FORCE}, and \textit{IN-OUT} \cite{kimmel2005metaphor, kimmel2009analyzing}. For instance, the \textit{IN-OUT} schema emerges from repeated experiences such as putting objects into and taking them out of containers, or entering and leaving bounded spaces. Drawing on this view, we suggest that when the structure underlying a narrative trope can be characterized in image-schematic terms, that structure can also be instantiated through bodily action. In other words, we use the spatial structure underlying tropes as a design basis for exploring how narrative meaning can be linked to embodied interaction.


Prior research on tangible interaction and image schemas in everyday environments has shown how physical affordances map onto image-schematic structures (\textit{e.g.}, \textit{IN-OUT}, \textit{FULL-EMPTY}) \cite{hurtienne2007image}, enabling abstract concepts to be represented through bodily interaction. We extend this logic to narrative interaction by mapping the image-schematic structure underlying a trope onto actions afforded by everyday objects. For example, \textit{a cup} affords actions that correspond spatially to the \textit{CONTAINER} schema, such as placing an object inside it (\textit{IN-OUT}) or pouring liquid out of it (\textit{FULL-EMPTY}). We treat the affordances of everyday objects as physical substrates through which image-schematic structures can be enacted. Interactive narrative research has argued that narrative meaning emerges not only from the presented content but also from the user's interaction with the system \cite{R7}. From this perspective, when users perform an embodied action on an everyday object whose affordances instantiate the image-schematic structure underlying a trope, the action participates in \textit{enacting} that trope's meaning.

Thus, we define the basic elements of Spatial Metaphor Interaction as follows:

\begin{enumerate}
    \item \textbf{Narrative Entry Point:} The moment at which an interaction is guided, aligned with key story events.
    
    \item \textbf{Everyday Objects:} Physical objects in the user’s environment provide affordances for interaction, where their functional properties convey metaphorical meaning.

    \item \textbf{Metaphorical Objects:} Virtual objects attached to physical objects represent the meaning of a trope, making abstract narrative elements perceptible in the MR experience.

    \item \textbf{Trope-Embodied Actions:} Through the affordances of physical objects, users perform actions that embody the trope’s metaphorical mapping, allowing them to engage with the narrative through bodily action.
    
    \item \textbf{Environment Response:} Changes in the MR, triggered by trope-embodied actions on the virtual objects. It dynamically reveals the consequences of the action as the interaction unfolds.

\end{enumerate}

\subsection{Design Workshop}
To answer \textbf{RQ 1} (\textit{“What kinds of metaphorical interactions can represent tropes in MR?”}), we conducted a design workshop with six storytelling experts. The goals of the workshop were twofold: (1) to develop interaction ideas grounded in tropes, and (2) to identify considerations necessary to ensure that experiencing these interactions alongside a narrative in MR would not disrupt immersion in the stories.

\begin{table*}[!h]
\centering
\caption{Overview of trope categories from prior work \cite{S4}, 
with their core meanings and narrative examples.}
\Description{
A table summarizing ten trope categories from prior work, along with their core meanings and narrative examples. The categories include Hinting at the Future, Uncovering Meaning, Facing Reality, Causing Consequences, Experiencing Supernatural, Being Dominated, Crossing Boundaries, Missing Connections, Resisting Outcomes, and Lacking Information. Each row describes the category’s core meaning and provides a representative example from well-known films or stories.
}
\label{tab:trope-categories}

\begin{tabular}{
    @{}
    >{\raggedright\arraybackslash}p{0.25\textwidth}
    >{\raggedright\arraybackslash}p{0.24\textwidth}
    >{\raggedright\arraybackslash}p{
        \dimexpr0.46\textwidth-4\tabcolsep\relax}
    @{}
}
\toprule
\textbf{Trope Category} & \textbf{Core Meaning} & \textbf{Narrative Example} \\
\midrule

(a) Hinting at the Future
& An early detail that becomes crucial later 
& A plain rock hammer was a key for the escape in \textit{The Shawshank Redemption}. \\

(b) Uncovering Meaning
& Revealing hidden identity or truth 
& A suspect's identity is uncovered in \textit{The Usual Suspects}. \\

(c) Facing Reality 
& Realizing the true nature of a situation 
& Distinguishing dream from reality in \textit{Inception}. \\

(d) Causing Consequences 
& Actions leading to irreversible outcomes 
& Creating a creature leads to unintended consequences in \textit{Frankenstein}. \\

(e) Experiencing Supernatural
& Supernatural forces defying expected rules
& An unseen presence causes objects to move on their own in \textit{Paranormal Activity}. \\

(f) Being Dominated 
& Loss of agency under external control 
& A corporation controls replicants in \textit{Blade Runner}. \\

(g) Crossing Boundaries 
& Breaking narrative boundaries 
& A character encounters the boundary between two worlds in \textit{The Truman Show}. \\

(h) Missing Connections 
& Loss or alteration of relationships or memory 
& Memories of a relationship are erased in \textit{Eternal Sunshine of the Spotless Mind}. \\

(i) Resisting Outcomes
& Attempting to alter a predetermined outcome 
& Trying to escape death but failing in \textit{Final Destination}. \\

(j) Lacking Information 
& Limited knowledge for perception or behavior 
& The Phantom is introduced as a mysterious man in \textit{The Phantom of the Opera}. \\

\bottomrule
\end{tabular}
\end{table*}

\subsubsection{Participants}
We recruited experts through a job community platform, requiring at least 3 years of professional experience in storytelling. Participants had an average of 5.5 years of experience and included professionals such as screenwriters and instructors teaching literature-related courses (5 female, 1 male; $M_{\mathrm{age}}=26.5$, $SD_{\mathrm{age}}=6.73$). None of the experts had a prior relationship with any member of the research team. All experts had prior experience with AR/VR technologies.

\subsubsection{Representative Physical Objects}
To ground Spatial Metaphor Interaction in everyday objects, we selected ten common objects familiar in daily life \cite{monteiro2023teachable, takahira2025insitutale, gong2023affordance} and spanning a range of physical properties and affordances \cite{S1}: \textit{cup, pen, cabinet, trash bin, scissors, chair, paper, eraser, desk lamp,} and \textit{box}. These object categories were selected based on the Objects365 dataset \cite{shao2019objects365} to provide a standardized set of objects for ideation. We argue that the interaction concepts are not limited to these exact objects, but can extend to other everyday objects with similar affordances \cite{gibson2014ecological}.

\subsubsection{Trope Categories}
Based on prior research and trope collections from TV Tropes\footnote{https://tvtropes.org/}, we curated a set of narrative tropes and organized them into higher-level categories \cite{S4}, with minor refinements to ensure a coherent set for our study. In total, 40 tropes across these categories were used for ideation. Table~\ref{tab:trope-categories} presents the ten trope categories provided to experts as a basis for ideation. The specific tropes included in each category are listed in Appendix ~\ref{sec:detailed_list_tropes}.

\subsubsection{Procedure}
The workshop was conducted in two groups of three participants, each session lasting 2 hours. After a 10-minute introduction to the workshop and the concept, participants brainstormed ideas for 80 minutes. They then discussed how to design Spatial Metaphor Interaction in MR without disrupting immersion for 20 minutes. We screened the 180 initial ideas and excluded those outside the scope, such as interactions using haptic or olfactory senses, resulting in a total of 141 ideas for analysis. Each idea was coded based on the elements of the Spatial Metaphor Interaction: \textit{everyday objects}, \textit{trope-embodied actions}, \textit{metaphorical objects}, and \textit{environment response}. Regarding the \textit{narrative entry point} of interactions, we discussed with the experts when the audience should engage in Spatial Metaphor Interactions within the narrative.

\subsection{Spatial Metaphor Interaction Design}
Based on an inductive coding process \cite{S6}, we ultimately derived six interaction types of Spatial Metaphor Interaction. We identified recurrent mappings across interaction types and trope categories in Table~\ref{tab:trope-categories}. The figures in this section present sketches of ideas from the workshop, along with explanations of how they can be related to the image schemas \cite{hurtienne2007image} described in Section 3.1.

\subsubsection{Revealing What Was Hidden}
\begin{figure}[!h]
  \includegraphics[width=1\columnwidth]{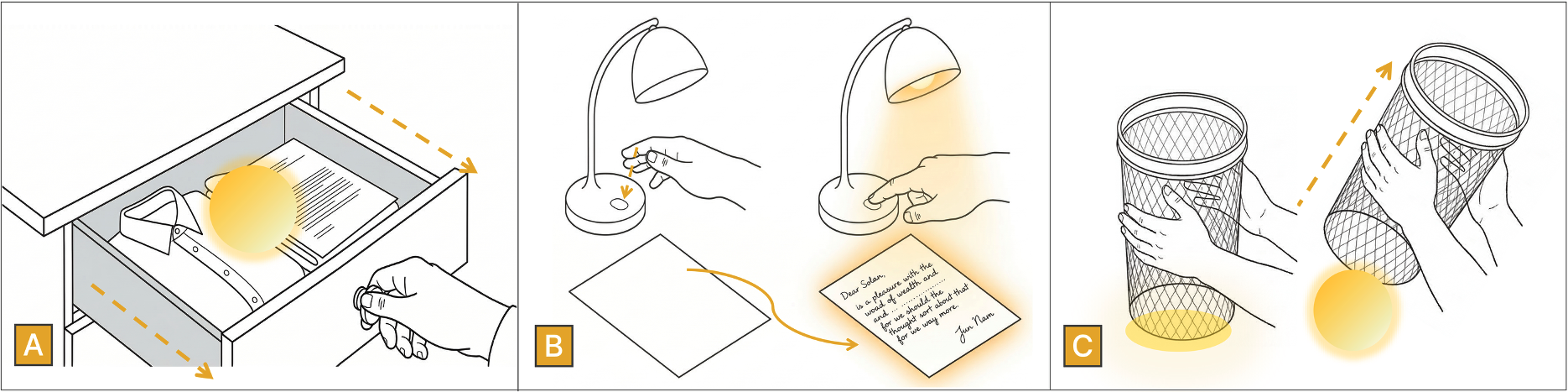}
    \caption{Revealing What Was Hidden: (A) Opening a cabinet uncovers a concealed metaphorical object, (B) Turning on a desk lamp reveals a hidden message on the paper, (C) Lifting a trash bin exposes a metaphorical object hidden underneath.}
    \Description{
    Revealing What Was Hidden. A set of interactions where hidden metaphorical content is revealed through object use: (A) opening a cabinet exposes a concealed glowing object, (B) turning on a desk lamp reveals a hidden message on paper, and (C) lifting a trash bin uncovers a metaphorical object beneath it.
    }
  \label{fig:interaction1}
\end{figure}

Revealing What Was Hidden interactions involve users uncovering metaphors that were previously concealed within everyday objects (Figure~\ref{fig:interaction1}). Experts most frequently associated this interaction with tropes that reveal the meaning of objects or situations (Table~\ref{tab:trope-categories}(a): 33.33\%), followed by tropes about discovering hidden meaning (Table~\ref{tab:trope-categories}(b): 18.52\%). This indicates that experts saw uncovering something hidden as a fitting way to express the disclosure or discovery of meaning. In the workshop, an expert proposed using a desk lamp to reveal a hidden message. When the user switches it on, it illuminates a sheet of paper, revealing a message (Figure~\ref{fig:interaction1}B). In this way, switching on the lamp enacts the discovery of a hidden truth, with the \textit{DARK--BRIGHT} schema capturing the shift from concealment to visibility.

\subsubsection{Eliciting Responses}
\begin{figure}[!h]
  \includegraphics[width=1\columnwidth]{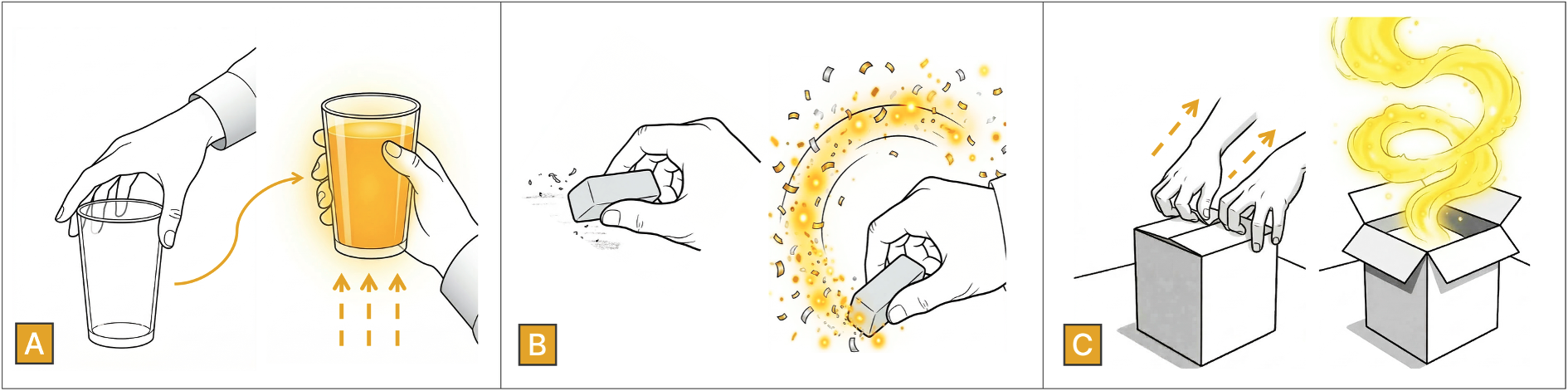}
    \caption{Eliciting Responses: (A) Picking up an empty cup causes it to fill with a drink as a reward, (B) Rubbing the surface with an eraser triggers a burst of luminous fragments, (C) Opening a box releases a swirling smoke.}
    \Description{
    Eliciting Responses. Interactions where user actions trigger immediate metaphorical changes: (A) picking up an empty cup causes it to fill with liquid, (B) rubbing a surface with an eraser generates a burst of glowing fragments, and (C) opening a box releases swirling luminous smoke.
    }
  \label{fig:interaction2}
\end{figure}

Eliciting Response interactions involve user actions on everyday objects that trigger metaphorical changes (Figure~\ref{fig:interaction2}). Experts most frequently associated this interaction with tropes in which a character confronts an emerging reality (Table~\ref{tab:trope-categories}(c): 19.35\%) and tropes in which a character's actions lead to lasting consequences (Table~\ref{tab:trope-categories}(d): 16.13\%). These associations suggest that environment responses triggered by users' embodied actions can make shifts in a character's circumstances visible. One workshop example used this response to show how an action can lead to a visible outcome. When the user picks up an empty cup, virtual liquid rises inside it, representing the reward the character receives (Figure~\ref{fig:interaction2}A). Because a cup is a \textit{CONTAINER}, filling it provides a recognizable way to depict the character receiving something. This shift reflects the \textit{FULL--EMPTY} schema, linking the environmental change to the user's action.

\subsubsection{Breaking the Expected Rule}
\begin{figure}[!h]
  \includegraphics[width=1\columnwidth]{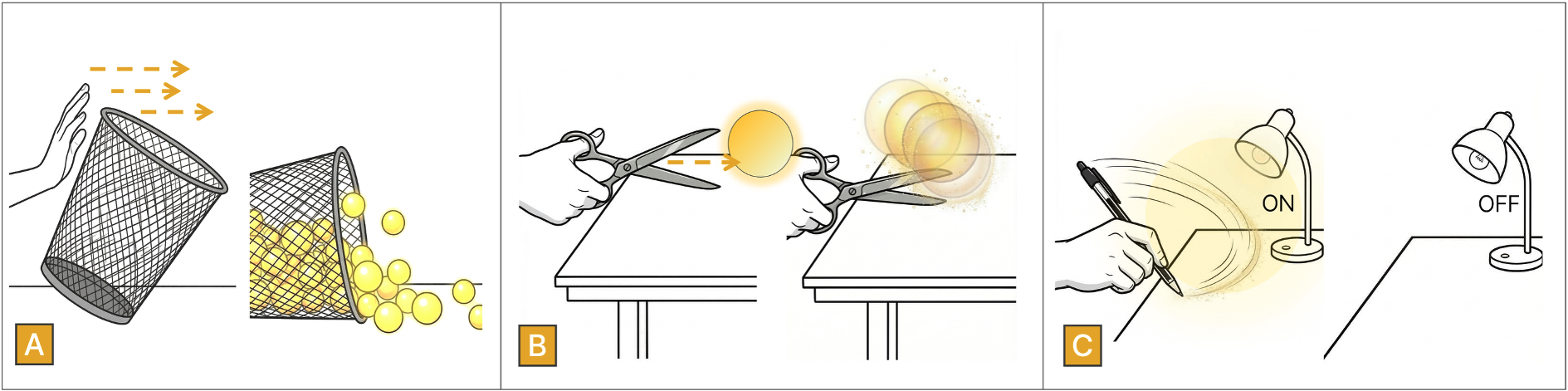}
    \caption{Breaking the Expected Rule: (A) Tilting a trash bin makes a metaphorical object spill out, (B) Trying to catch a metaphorical object with scissors, but it drifts away, (C) Swinging a pen turns off a desk lamp, producing a blackout.}
    \Description{
    Breaking the Expected Rule. Interactions that violate typical object affordances: (A) tilting a trash bin causes metaphorical objects to spill out, (B) attempting to catch a floating object with scissors fails as it drifts away, and (C) swinging a pen turns off a desk lamp, resulting in darkness.
    }
  \label{fig:interaction3}
\end{figure}

Breaking the Expected Rule interactions depart from everyday expectations about how an object is used or what an action with it will do (Figure~\ref{fig:interaction3}). Experts most frequently associated this interaction with tropes in which the world operates under supernatural rules (Table~\ref{tab:trope-categories}(e): 36.36\%). One expert proposed turning off a distant desk lamp by swinging a pen in the air (Figure~\ref{fig:interaction3}C). By bypassing the physical \textit{CONTACT} normally involved in operating the switch, the action enacts a character's ability to affect objects at a distance. The workshop also included examples of using everyday objects for unexpected purposes, such as tilting a trash bin to spill the metaphorical objects it was meant to hold (Figure~\ref{fig:interaction3}A). The \textit{CONTAINER} schema captures the shift from objects held inside the bin to objects exposed outside it, where they become clues in the story.

\subsubsection{Observing the Unease}
\begin{figure}[!h]
  \includegraphics[width=1\columnwidth]{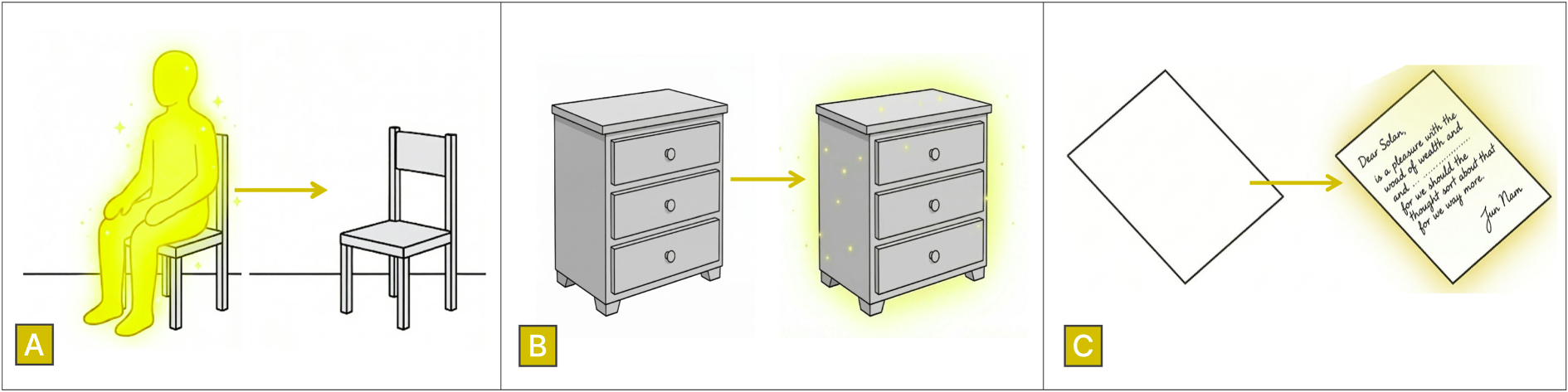}
    \caption{Observing the Unease: (A) A human silhouette sitting on a chair suddenly disappears, (B) A cabinet begins to glow all of a sudden, (C) A blank sheet of paper suddenly fills with a message.}
    \Description{
    Observing the Unease. Scenes where changes occur without direct user action: (A) a glowing human silhouette seated on a chair suddenly disappears, (B) a cabinet begins to emit light unexpectedly, and (C) a blank sheet of paper gradually fills with a written message.
    }
  \label{fig:interaction4}
\end{figure}

Observing the Unease interactions involve situations where environmental changes occur without direct user action, positioning the user as an observer (Figure~\ref{fig:interaction4}). Experts associated this interaction with tropes involving objects that foreshadow future events (Table~\ref{tab:trope-categories}(a): 19.23\%), changes driven by external systems or forces (Table~\ref{tab:trope-categories}(f): 15.38\%), and moments where the boundaries of the story world are exposed (Table~\ref{tab:trope-categories}(g): 15.38\%). Taken together, these associations suggest that environmental changes occurring without embodied action can give users clues about how to interpret the story. In line with this, one expert proposed the idea of a human silhouette sitting on a chair suddenly disappearing (Figure~\ref{fig:interaction4}A). This shift from occupied to empty can be interpreted as an instance of the \textit{FULL--EMPTY} schema, letting the user sense a character's absence without taking any action.

\subsubsection{Reinterpreting Meaning}
\begin{figure}[!h]
  \includegraphics[width=1\columnwidth]{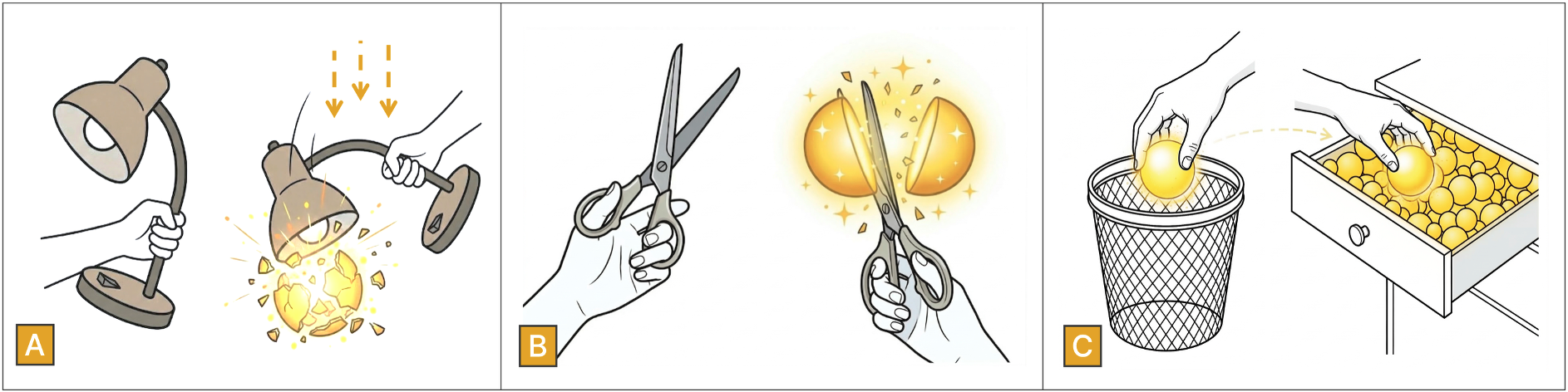}
    \caption{Reinterpreting Meaning: (A) Swinging a desk lamp means breaking trust, (B) Cutting a metaphorical object with scissors to challenge another idea, (C) Moving a metaphorical object from a trash bin to a cabinet gives it a new meaning.}
    \Description{
    Reinterpreting Meaning. Interactions that change the perceived meaning of objects: (A) swinging a desk lamp shatters a glowing object, suggesting broken trust, (B) cutting a glowing object with scissors alters its form and implication, and (C) moving a glowing object from a trash bin to a cabinet reassigns its meaning.
    }
  \label{fig:interaction5}
\end{figure}

Reinterpreting Meaning interactions involve users acting on objects to change how they are understood in the story (Figure~\ref{fig:interaction5}). Experts most frequently associated this interaction with tropes in which imagined elements become real (Table~\ref{tab:trope-categories}(c): 36.84\%), followed by tropes in which memories or associations tied to an object are altered or erased (Table~\ref{tab:trope-categories}(h): 31.58\%). This indicates that experts associated this interaction with cases where an object's everyday use can be drawn on to give it a chance to change the narrative flow. For example, the user retrieves a metaphorical object from a trash bin and places it in a cabinet (Figure~\ref{fig:interaction5}C). Since trash bins are for discarding and cabinets are for keeping, this action recasts the item as worth keeping. The \textit{IN--OUT} schema captures this movement between \textit{CONTAINER}s.

\subsubsection{Creating New Things}
\begin{figure}[!h]
  \includegraphics[width=1\columnwidth]{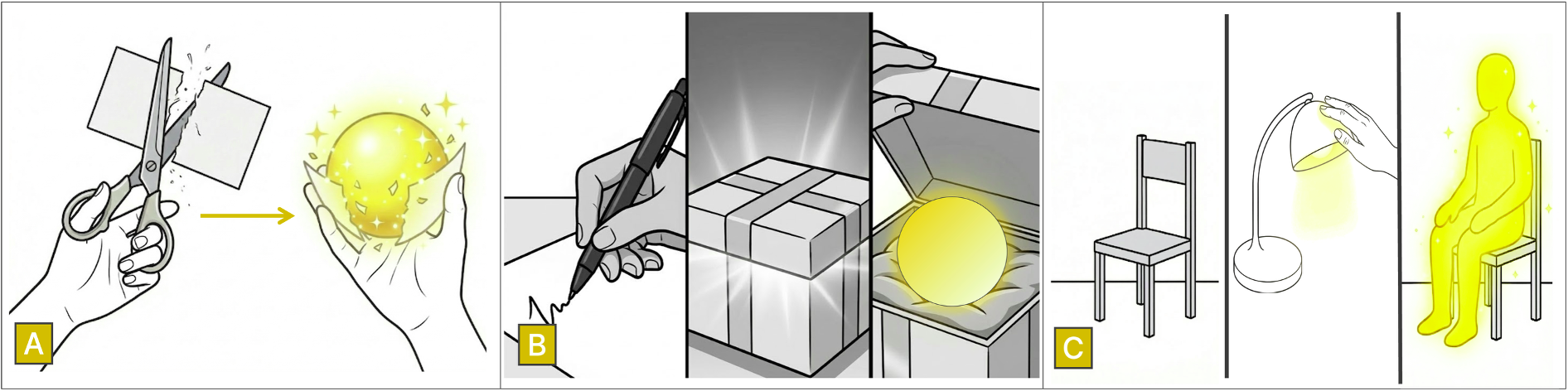}
    \caption{Creating New Things: (A) Cutting a piece of paper with scissors produces a new metaphorical object, (B) Writing on paper brings a new metaphorical object into the box, (C) Touching a desk lamp creates a glowing human figure sitting on a chair.}
    \Description{
    Creating New Things. Interactions that generate new metaphorical objects or entities: (A) cutting paper with scissors produces a new glowing object, (B) writing on paper creates a new object inside a box, and (C) touching a desk lamp brings a glowing human figure into existence on a chair.
    }
  \label{fig:interaction6}
\end{figure}

Creating New Things interactions involve users generating new metaphorical objects that did not previously exist in the environment (Figure~\ref{fig:interaction6}). Experts most frequently associated this interaction with tropes in which newly introduced elements foreshadow future events (Table~\ref{tab:trope-categories}(a): 37.50\%). This indicates that experts related this interaction to introducing new narrative meaning into the scene, hinting at what comes next. For instance, writing on a sheet of paper makes a new metaphorical object appear inside an empty box (Figure~\ref{fig:interaction6}B), which can correspond to a story moment where a character's effort yields a result. This shift can be interpreted as the \textit{FULL--EMPTY} schema, attributing the appearance of the box's contents to the user's embodied action.

\subsection{Design Requirements}
Based on discussions with storytelling experts, we derived the following design requirements (DRs) to enhance users’ narrative experience with Spatial Metaphor Interaction while minimizing potential disruptions by carefully considering the narrative entry point.

\begin{itemize}
    \item \textbf{DR 1:} Make abstract tropes explicit at the level of interaction rules, grounded in \textit{embodied actions} on \textit{everyday objects}.
    \item \textbf{DR 2:} Design \textit{metaphorical objects} whose meanings are easy to understand while allowing for flexible interpretation based on \textit{environmental responses}.
    \item \textbf{DR 3:} Align the \textit{narrative entry point} of interactions with the storyline (\textit{e.g.}, chapters or key story moments) to maintain immersion without disrupting story flow.
\end{itemize}
\section{System}
\begin{figure*}[t]
  \includegraphics[width=.9\textwidth]{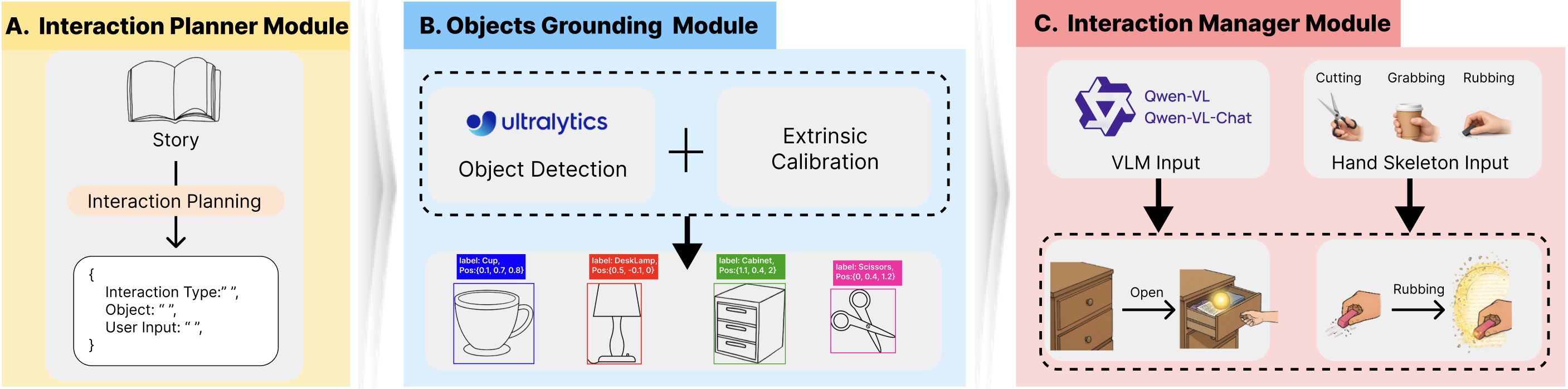}
  \caption{Overview of Spatial Metaphor Interaction system pipeline: (A) Interaction Planner, (B) Objects Grounding and Visualization, and (C) Interaction Manager.}
  \Description{
  An overview of the Spatial Metaphor Interaction system pipeline with three components. (A) The Interaction Planner Module takes a story as input and generates an interaction plan specifying interaction type, objects, and user input. (B) Objects Grounding Module combines object detection and extrinsic calibration to identify and localize real-world objects (e.g., cup, lamp, cabinet, scissors) in 3D space. (C) The Interaction Manager Module integrates vision-language model input and hand-skeleton tracking to recognize user actions (e.g., cutting, grabbing, rubbing) and to trigger corresponding mixed-reality interactions and visual effects.
  }
  \label{fig:pipeline}
\end{figure*}

Based on this concept, our system consists of three main components: (1) an interaction planner that generates an interaction plan from a story and surrounding everyday objects, (2) an object grounding and visualization module that estimates object locations and aligns them with the real-world environment, and (3) an interaction manager that supports embodied interaction and renders MR content and visual effects. Figure~\ref{fig:pipeline} describes the overall system pipeline and Appendix~\ref{sec:system_usage_scenario} describes the overall system usage scenario.

\subsection{Apparatus}
We implemented the object grounding and visualization module by mounting an Intel RealSense D415 depth camera \cite{intel_Realsense_d415} onto the Meta Quest 3 headset. The MR interaction and object visualization were executed on the Quest 3, while a GPU-equipped desktop PC (GeForce RTX 4090, Intel i9 CPU, 32 GB RAM) served as the backend server. We used Unity \cite{unity} to develop the MR environment and handle embodied interactions. The Unity application communicates with a Python-based desktop server via a WebSocket protocol. Appendix~\ref{sec:headset_config} shows the mounted configuration of the depth camera on the device.

\subsection{Interaction Planner Module}
 The Interaction Planner is an LLM-based backend module that operates at the initial stage of our system pipeline (Figure~\ref{fig:pipeline}), automatically generating interaction plans. Its purpose is to automate the planning role performed by storytelling experts during our workshop. It takes a full story text and its surrounding objects' category as input and generates a plan based on interaction plan template. The interaction plan template is grounded in the Spatial Metaphor Interaction concept described in Section 3.1. In addition to the five basic elements (\textit{narrative entry point}, \textit{everyday objects}, \textit{metaphorical objects}, \textit{trope-embodied actions}, and \textit{environment response}), we incorporate the \textit{interaction type}, derived from Section 3.3, as an element of the interaction plan template. Following this template, we developed a prompt that describes our interaction types, explains each component of the output template, and defines the generation rules (see Appendix~\ref{sec:prompt_instructions} for the prompt instructions and template). OpenAI's GPT-5.4 model\footnote{https://developers.openai.com/api/docs/models/gpt-5.4} was used to develop the interaction planner.

\subsection{Object Grounding and Visualization Module}
To ground everyday objects in the MR environment, we acquired RGB and depth frames from the Intel RealSense D415 at 15 and 10 fps, respectively, which was rigidly mounted above the Quest 3. Using YOLOv11n \cite{yolo11_ultralytics}, we detected 2D bounding boxes and extracted depth values at their centroids. We performed marker-based extrinsic calibration to estimate the transformation from $R_{coord}$ (RealSense depth camera coordinate system) to $Q_{coord}$ (Quest 3 left camera coordinate system).

The bounding boxes and depth values were transmitted from the desktop server via WebSocket to reconstruct 3D points in the RealSense coordinate system and transform them into the Quest camera space. We positioned virtual objects along rays from the Quest camera using the externally estimated depth, as the Quest depth API provided insufficient accuracy for small objects such as pens and scissors. Each detected object was visualized as a small cube, and its world position was stored upon user confirmation via a controller trigger for subsequent interaction.

\subsection{Interaction Manager Module}
\subsubsection{Interaction Execution}
Based on the saved world positions of the target objects, the Interaction Manager changes the system mode from object grounding to interaction mode. It then determines whether the interaction should be performed using VLM-based object state estimation or user hand-state estimation.

We selected Qwen-VL-Chat \cite{Qwen-VL} as the VLM model and tracked object states at 1 Hz, considering synchronization and network latency. For example, the model monitors the state of the cabinet (open or closed), trash bin (tipped over or upright), and letter (presence of the word \textit{“open”}). Participants manipulated the objects following the instruction, such as, \textit{“Open the cabinet and discover what’s hidden!”}. When the VLM consistently recognized the object state over a predefined threshold of consecutive frames, the interaction output was triggered\footnote{In the \textit{“Observing the Unease”} interaction, which does not require user action, we did not provide any instructional UI to guide users’ attention toward the direction of the spatial audio.}. 

For hand pose tracking, we used the Meta Core SDK \cite{meta2025core} to obtain streaming of wrist and fingertip skeletal positions. Based on these skeletal positions and their distances to the virtual objects generated for embodied interaction, we heuristically defined and implemented gestures such as rubbing, grabbing, swinging, and cutting with scissors. Participants follow the instructions to form specific hand poses and perform gesture actions in a step-by-step manner using both physical and virtual objects. When the gesture is correctly recognized at each step, the interaction output is played.

When the interaction is successfully executed, either through hand pose tracking or VLM-based recognition, the interaction output is displayed through the HMD. For example, in an interaction where the user cuts a virtual object with scissors (an everyday object), if the user successfully performs the ‘cutting’ gesture at the intended location, the virtual object is split in half and disappears. We implemented three types of VLM-based interactions, seven types of hand skeleton-based interactions, and two types of time-based interactions, in which the result is automatically displayed at a specific moment. 

\subsubsection{Spatial Audio}
Since our interactions are situated in MR and involve physical objects, spatial perception plays an important role. To accomplish this, we chose to present the story using audio feedback and used the 3D audio spatialization feature of the Meta XR Audio SDK \cite{MetaXRAudioSDK}. We made the audio source appear to originate from the locations of the physical objects. The audio source is initially executed through the default audio system; however, at a specific point in the story, the audio source is remapped to the world position of the object used for the interaction and projected toward the participants. In this way, participants are guided to attend to the location from which the sound emerges.

\section{User Study}

To answer \textbf{RQ 2} (\textit{“Does Spatial Metaphor Interaction enhance users’ immersive narrative experience?”}), we conducted a within-subject user study with 18 participants across three conditions, designed to distinguish the effect of the trope-embodied actions from the additional contribution of MR interaction to users’ narrative experience. Since our approach consists of two separable interaction-related stages (interaction planning \& interaction managing), we focus on evaluating the managing stage in this section. To do this, we fixed the interaction plans in advance, which allowed us to isolate the effect of experiencing Spatial Metaphor Interaction on users’ narrative experience. We evaluate the planning stage separately in Section 6.

\subsection{Study Design}

\subsubsection{Conditions \& Story Stimuli}
\begin{figure}[!h]
  \centering
  \includegraphics[width=.98\columnwidth]{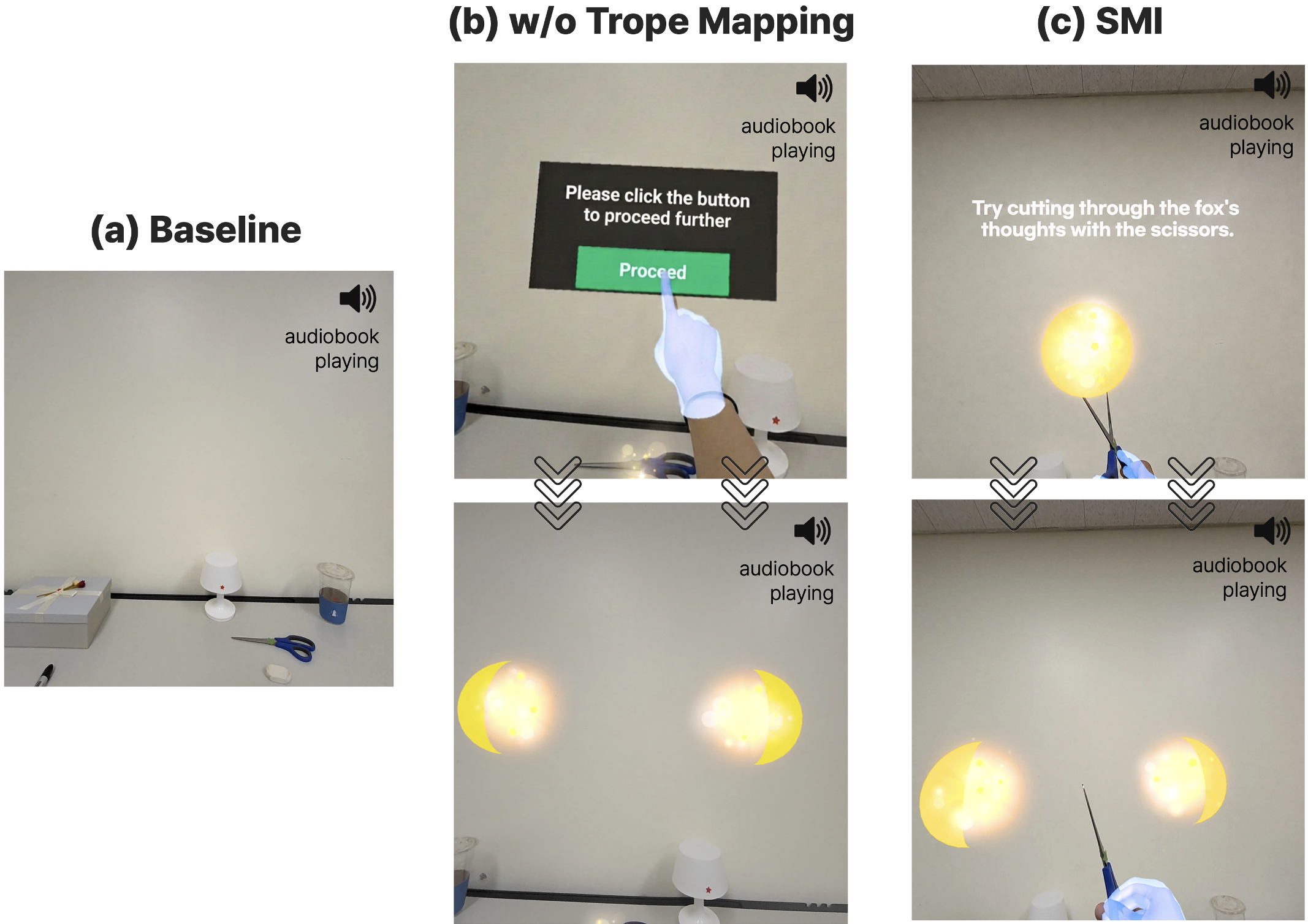}
  \caption{Example interaction sequence across the three experimental conditions: 
  (a) In the \textit{Baseline} condition, participants only listen to the audiobook; 
  (b) In the \textit{w/o Trope Mapping} condition, participants use a virtual button to trigger the Environment Response without a Trope-Embodied Action;
  (c) In the \textit{SMI} condition, participants enact a Trope-Embodied Action by using an Everyday Object (scissors) to cut the Metaphorical Objects representing the fox’s thoughts, triggering the same Environment Response.}
  \Description{
  Comparison of interaction sequences across three experimental conditions. In (a) Baseline, the participant views the scene while only listening to the audiobook. In (b) w/o Trope Mapping, the participant selects a virtual ``Proceed'' button with their hand, which triggers a visual Environment Response showing two glowing yellow forms. In (c) SMI, an instruction asks the participant to cut through the fox's thoughts with scissors; the participant uses physical scissors to perform the cutting action, triggering the same visual Environment Response. Downward arrows indicate the transition from the participant action to the resulting Envirocnment Response.
  }
  \label{fig:conditions}
\end{figure}

We conducted a user study comparing three conditions (Figure~\ref{fig:conditions}): MR interactions with trope-embodied actions (\textit{SMI}), MR interactions without trope-embodied actions (\textit{w/o Trope Mapping}), and an audiobook-only condition (\textit{Baseline}). The \textit{w/o Trope Mapping} condition was designed to compare with SMI, preserving active user input and exposure to the story-related MR effects while removing the defining component of image-schematic mapping between the performed action and the narrative trope. Participants pressed a virtual button with their index finger to trigger the corresponding MR effect. Drawing on prior work on direct-touch and virtual-button interaction in head-mounted AR/MR, we adopted virtual-button touch as a semantically neutral trigger \cite{cabric2021predictive,wolf2018performance}. In contrast, in the \textit{SMI} condition, participants performed trope-embodied actions with everyday objects that were deliberately mapped to the image-schematic structures underlying the narrative tropes.

The comparison between {\textit{w/o Trope Mapping}} and {\textit{SMI}} allowed us to examine whether aligning trope-embodied actions with narrative structures through trope-based mapping contributes to users' immersive narrative experience beyond the effects of MR presentation and generic interaction alone. The comparison between \textit{Baseline} and \textit{w/o Trope Mapping} examines the effect of adding trope-related environment response to the audiobook experience. Across all three conditions, we presented the narratives in audiobook form to incorporate spatial audio into the experience. Based on the design workshop, we selected 12 interactions (two for each of the six interaction types) and curated corresponding story stimuli. To fit the study duration, we used concise narratives such as Aesop’s Fables and the One Thousand and One Nights, resulting in a total of 12 stories (see Appendix~\ref{sec:story_stimuli}.1 for details).

\subsubsection{Participants}
We obtained IRB approval from an anonymous institution and recruited 18 participants from a local university community (11 male, 7 female; $M_{\mathrm{age}} = 24.28$, $SD_{\mathrm{age}} = 3.68$). 17 participants had prior experience with AR/VR technologies: 16 had used AR/VR headsets, while one had experience with mobile AR. Additionally, all participants reported consuming narrative-based content (\textit{e.g.}, movies, dramas, audiobooks, podcasts) for at least 1–3 hours per week or more. While participants were recruited from the same institution as the research team, none had a prior relationship with any member of the team. Participants received \$20 as compensation.

\begin{figure*}[t]
  \includegraphics[width=\textwidth]{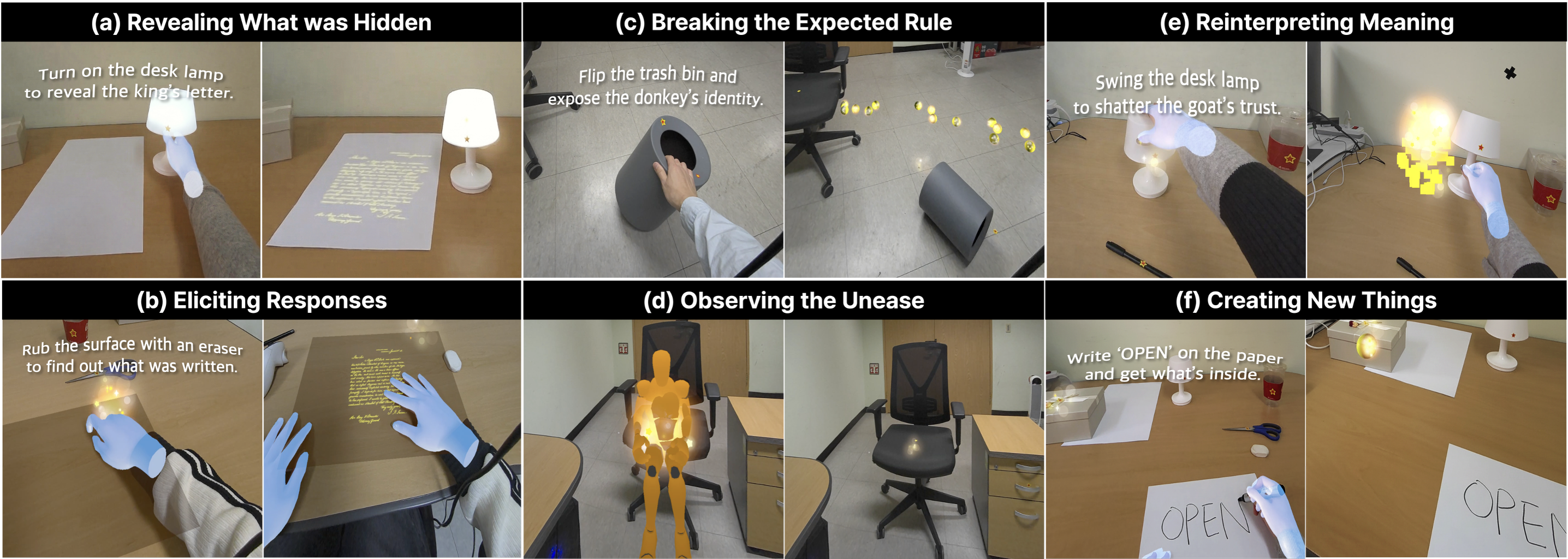}
  \caption{Examples of six types of Spatial Metaphor Interaction: (a) revealing the hidden letter by turning on the desk lamp, (b) eliciting written traces by rubbing the surface with an eraser, (c) exposing the donkey’s identity by flipping the trash bin, (d) observing the absence of a person as the human figure disappears from the chair, (e) shattering the goat’s trust by swinging the desk lamp, and (f) getting what’s inside by writing “OPEN” on the paper.}
  \Description{
  A set of first-person mixed-reality snapshots illustrating six types of Spatial Metaphor Interaction used in the user study. Each pair of images shows before-and-after states of interaction: (1) revealing hidden content by turning on a desk lamp, (2) eliciting responses by rubbing a surface to reveal text, (3) breaking expected rules by flipping a trash bin to expose metaphorical elements, (4) observing unease as a glowing human figure disappears from a chair, (5) reinterpreting meaning by swinging a lamp to shatter a glowing object, and (6) creating new things by writing on paper to generate a virtual object.
  }
  \label{fig:process}
\end{figure*}

\subsubsection{Procedure}
To compare the three conditions (\textit{SMI} and \textit{w/o Trope Mapping} and \textit{Baseline}), we counterbalanced the conditions and story stimuli. The conditions were anonymized as A (\textit{Baseline}), B (\textit{w/o Trope Mapping}), and C (\textit{SMI}) during the study. In each condition, participants experienced two different stories. Each participant experienced six different stories out of a total of 12 stories, and each of the 12 stories was evaluated 9 times in total with counterbalance applied. Appendix~\ref{sec:counterbalancing} shows how stories were assigned to conditions and how trials were ordered across participants. For each trial, participants first experienced the story and then completed a questionnaire evaluating their experience. On average, \textit{SMI} took 1.68 minutes ($SD = 0.26$), and \textit{w/o Trope Mapping} took 1.53 minutes on average ($SD = 0.27$), while the \textit{Baseline} took 1.22 minutes on average ($SD = 0.25$). We used short stories based on prior work suggesting that even brief narratives (\textit{e.g.}, 30 seconds) can produce transportation effects \cite{green2024narrative}. A post-study interview was conducted after participants completed all three conditions and lasted approximately 10 minutes. The interview was scheduled for the end of the study to minimize potential bias.

\subsubsection{Evaluation Metrics}
We evaluated three aspects of participants' experience: \textit{immersive narrative experience}, \textit{overall user experience}, and \textit{perceived workload}. For the immersive narrative experience, we used two narrative research surveys: narrative transportation and character identification. Both scales used 7-point Likert response formats:
\begin{itemize}
    \item \textbf{Narrative Transportation:} We used the \textit{Transportation Scale developed by Green and Brock} \cite{U1} to assess narrative immersion. Of the original 11 items, one was excluded due to low reliability \cite{cohen2015tempering}, leaving 10 items.
    \item \textbf{Character Identification:} We used \textit{Cohen’s identification scale} \cite{U2} to measure the degree to which participants identified with the main character during the story experience.
\end{itemize}

Additionally, we used the \textit{User Experience Questionnaire–Short} (UEQ-S) \cite{U3} to evaluate overall user experience and \textit{NASA-TLX} \cite{U4} to measure participants’ perceived task load during the experience. Items with negative polarity were reverse-coded before analysis. We applied non-parametric repeated-measures tests throughout because all participants experienced all three conditions in a within-subjects design, the questionnaire data were ordinal\footnote{Responses were averaged across the two trials within each participant and condition (and across items for the composite scales), assuming approximately equal intervals between response categories for aggregation \cite{sullivan2013analyzing}. Given the debate over interval-level treatment of Likert-type responses \cite{jamieson2004likert}, we used rank-based tests to compare conditions.}
, and Shapiro–Wilk tests indicated non-normality for most measures. We used Friedman tests to detect overall differences and followed significant results ($\alpha = .05$) with post-hoc pairwise Wilcoxon signed-rank tests. $p$-values were Holm-adjusted to control the family-wise error rate across the three pairwise comparisons per measure. For the post-study interviews, the two first authors transcribed the participants' responses in the participants' native language using ClovaNote\footnote{\url{https://clovanote.naver.com/}}, and subsequently translated them into English.

\subsection{Immersive Narrative Experience}
To assess overall transportation and identification, we computed composite scores across items and the two trials for each participant and condition. Internal consistency of the immersive narrative measures was acceptable across the three conditions (\textit{Baseline}: Transportation $\alpha$ = .871, Identification $\alpha$ = .955; \textit{w/o Trope Mapping}: Transportation $\alpha$ = .874, Identification $\alpha$ = .936; \textit{SMI}: Transportation $\alpha$ = .773, Identification $\alpha$ = .901). Table~\ref{tab:narrative_results} summarizes the descriptive and inferential statistics for transportation and identification across the three conditions.

\subsubsection{Transportation to Narratives}
Narrative transportation scores were significantly higher in \textit{SMI} ($M=5.15$, $SD=0.77$) than in both the \textit{Baseline} ($M=4.46$, $SD=1.04$, $p_{\mathrm{Holm}}$=.029) and \textit{w/o Trope Mapping} ($M=4.81$, $SD=1.02$, $p_{\mathrm{Holm}}$=.035). In contrast, the difference between the \textit{Baseline} and \textit{w/o Trope Mapping} was not significant ($p_{\mathrm{Holm}}$=.136). Referring to an interaction in which cutting through metaphorical objects embodied the act of breaking a conventional assumption (Figure~\ref{fig:conditions}c), P12 stated, \textit{“Rather than only understanding the idea in my head, visualizing it and cutting through it with my own hand in space made it feel more real.”} In addition, participants noted that spatial audio directed their attention toward the everyday objects involved in trope-embodied actions and helped them become immersed in the interactions. P4 explained, \textit{“I found myself leaning toward the sound and moving in its direction, which led me to interact with the object. That made the experience feel more immersive.”} P15 similarly stated, \textit{“Having to turn my body toward the sound itself served as a trigger for the interaction. It felt like I was moving and reacting within the story.”}

On the other hand, \textit{w/o Trope Mapping} and \textit{Baseline} were often described as merely advancing the story or following a presented instruction. For instance, P13 explained: \textit{“Simply clicking or just listening felt like following what was presented to me, whereas performing an action felt like actively participating in the story.”} P18 recalled his experience had to reconsider the interaction’s narrative significance: \textit{“Because I was not interacting with the object where the effect appeared, I had to stop and think again, ‘How does this interaction connect to the story?’”} Also, P12 similarly described the virtual button as disruptive: \textit{“When the button appeared in the middle of the story, it felt like it broke my immersion. But acting myself was fascinating because it made me feel as though I were directly participating in the story.”} Thus, \textit{SMI} aligned participants’ trope-embodied actions with the narrative’s meaning, supporting them in concretizing that meaning and recognizing consequential moments, thereby leading to significantly higher narrative transportation.

\begin{table*}[t]
\centering
\caption{Comparison of immersive narrative experience across the three conditions:
\textit{Baseline}, \textit{w/o Trope Mapping (w/o Map.)}, and \textit{SMI}.
Values are reported as mean (SD). Friedman tests were followed by pairwise
Wilcoxon signed-rank tests with Holm correction. Pairwise values are
Holm-adjusted $p$-values
($^{*}p<.05$, $^{**}p<.01$.)}
\Description{
Comparison of Transportation and Identification across the three conditions: Baseline, w/o Trope Mapping, and SMI. For both measures, mean ratings increase from Baseline to w/o Trope Mapping to SMI. Transportation differs significantly across conditions, with SMI significantly higher than both Baseline and w/o Trope Mapping, while Baseline and w/o Trope Mapping do not significantly differ. Identification also differs significantly across conditions; SMI is significantly higher than Baseline, whereas the other pairwise comparisons are not significant. Values are reported as means with standard deviations, with Friedman tests followed by Holm-adjusted pairwise Wilcoxon signed-rank tests.
}
\label{tab:narrative_results}

\setlength{\tabcolsep}{3.5pt}

\begin{tabular*}{\textwidth}{@{\extracolsep{\fill}}lcccccccc@{}}
\toprule
& \multicolumn{3}{c}{\textbf{Condition}}
& \multicolumn{2}{c}{\textbf{Friedman}}
& \multicolumn{3}{c}{\textbf{Pairwise $p_{\mathrm{Holm}}$}} \\
\cmidrule(lr){2-4}
\cmidrule(lr){5-6}
\cmidrule(lr){7-9}

\textbf{Measure}
& \textbf{Baseline}
& \textbf{w/o Map.}
& \textbf{SMI}
& $\boldsymbol{\chi^2(2)}$
& $\boldsymbol{p}$
& \shortstack{\textbf{Baseline--}\\\textbf{w/o Map.}}
& \shortstack{\textbf{Baseline--}\\\textbf{SMI}}
& \shortstack{\textbf{w/o Map.--}\\\textbf{SMI}} \\
\midrule

\textbf{Transportation}
& 4.46 (1.04)
& 4.81 (1.02)
& 5.15 (0.77)
& 9.83
& $.007^{**}$
& $.136$
& $\mathbf{.029^{*}}$
& $\mathbf{.035^{*}}$ \\

\textbf{Identification}
& 4.49 (1.31)
& 5.04 (1.03)
& 5.30 (0.94)
& 8.65
& $.013^{*}$
& $.070$
& $\mathbf{.009^{**}}$
& $.133$ \\

\bottomrule
\end{tabular*}
\end{table*}

\subsubsection{Identifying Self as the Main Character}
Identification scores were significantly higher in \textit{SMI} ($M=5.30$, $SD=0.94$) than in the \textit{Baseline} ($M=4.49$, $SD=1.31$, $p_{\mathrm{Holm}}$=.009). However, \textit{SMI} did not differ significantly from \textit{w/o Trope Mapping} ($M=5.04$, $SD=1.03$, $p_{\mathrm{Holm}}$=.133). The interviews illustrate how mapped actions supported identification by placing participants in the main character’s situation through their own actions. P15 described this most clearly when recalling the interaction of turning on the desk lamp (Figure~\ref{fig:process}a): \textit{“When I turned on the light, I felt like I was sitting there as the main character, turning on the light and reading the note.”} For P6, bodily involvement in \textit{SMI} also helped make the main character’s situation more intelligible: \textit{“Doing the actions myself helped me understand what was happening in the story, and that made it easier to understand the main character.”} P1 also noted, \textit{“When I interacted with the story, I felt closer to the characters. When I was just listening, I just felt more like an audience member rather than being someone in the story. But interacting made me feel like I was an actual character inside the story.”}

For some participants, this alignment became strong enough to produce a momentary sense of becoming the character. Reflecting on a scene in which a person disappeared from a chair (Figure~\ref{fig:process}d), P4 explained, \textit{“At the end, it felt as though I was the one missing my daughter.”} P13 similarly connected this feeling to the plausibility of the enacted action: \textit{“When I turned on the lamp, I felt like I was acting as the main character. The shoemaker had been disappointed, and turning on the lamp felt like something the disappointed shoemaker would actually do.”} Together, these accounts suggest that identification emerged when participants could enact actions that made sense from within the main character’s situation, bringing their bodily action and interpretation of the character into closer alignment.

\subsection{User Experience and Workload}
To examine item-level differences in UEQ-S and NASA-TLX ratings, we averaged the two trials within each condition for each participant. Because the item responses were ordinal and at least one paired-difference distribution was non-normal for each item, we conducted Friedman tests with Holm correction across items within each questionnaire. Significant omnibus effects were followed by pairwise Wilcoxon signed-rank tests with Holm correction within each item. For the detailed statistical results of UEQ-S and NASA-TLX, please refer to Appendix~\ref{sec:uxworkload}.

\subsubsection{An Engaging and Novel Experience}
\begin{figure*}[t]
  \includegraphics[width=.98\textwidth]{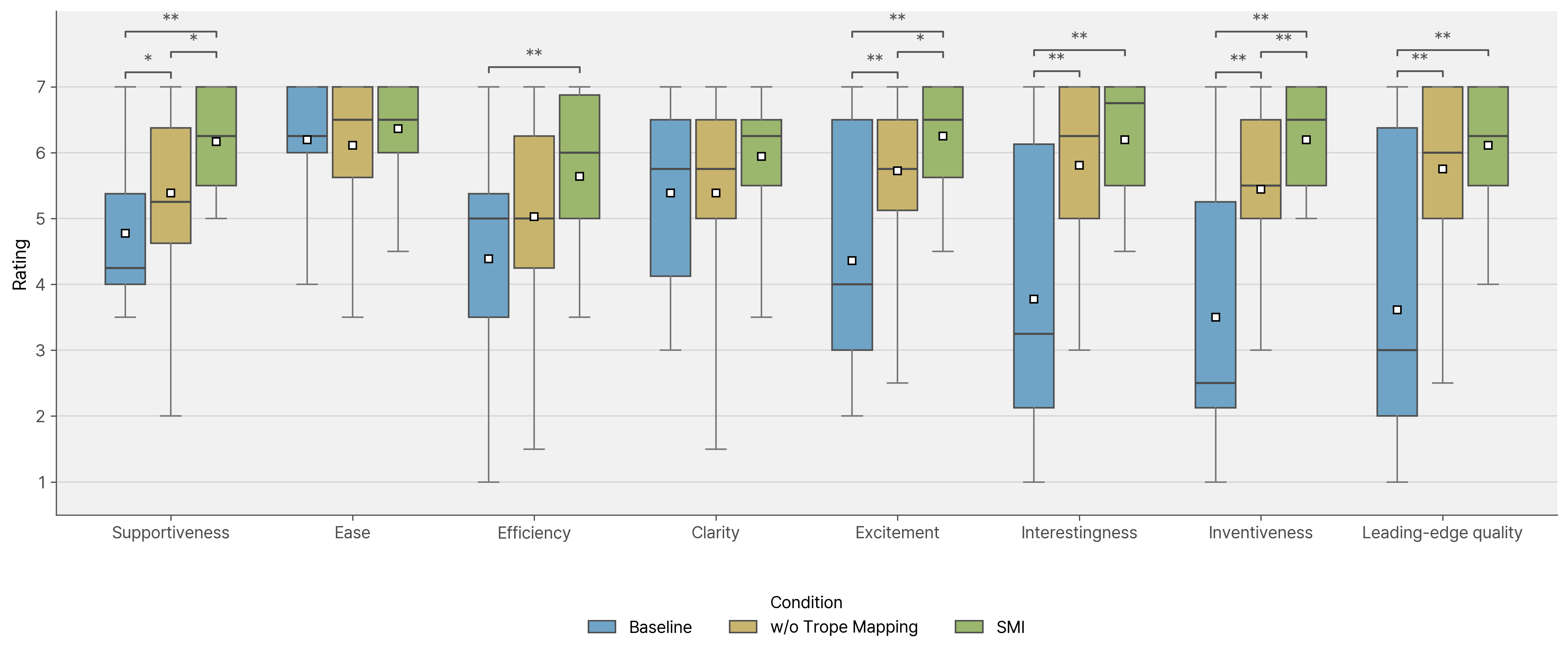}
  \caption{Comparison of the eight UEQ-S item ratings across the three conditions. Brackets indicate Holm-adjusted pairwise differences ($^{*}p<.05$, $^{**}p<.01$).}
  \Description{
  Grouped boxplots compare ratings for the eight UEQ-S items across Baseline, w/o Trope Mapping, and SMI on a 1--7 scale. SMI generally receives the highest ratings, particularly for supportiveness, efficiency, excitement, interestingness, inventiveness, and leading-edge quality, while w/o Trope Mapping tends to fall between SMI and Baseline. Baseline shows notably lower ratings for excitement, interestingness, inventiveness, and leading-edge quality. Ratings for ease and clarity are relatively similar across the three conditions. Brackets above the boxplots indicate significant Holm-adjusted pairwise differences for supportiveness, efficiency, excitement, interestingness, inventiveness, and leading-edge quality, while no significant pairwise differences are shown for ease or clarity. Boxes represent the rating distributions, horizontal lines indicate medians, and white square markers indicate means.
  }
  \label{fig:ueq_boxplots}
\end{figure*}

Figure~\ref{fig:ueq_boxplots} visualizes the item-level UEQ-S ratings. Pairwise comparisons showed that \textit{SMI} received significantly higher ratings than both the \textit{Baseline} and \textit{w/o Trope Mapping} for supportiveness ($p_{\mathrm{Holm}}=.002$ and $.014$, respectively), excitement ($p_{\mathrm{Holm}}=.002$ and $.022$), and inventiveness ($p_{\mathrm{Holm}}=.003$ and $.004$). \textit{SMI} was also rated significantly higher than the \textit{Baseline} for efficiency ($p_{\mathrm{Holm}}=.002$), interestingness ($p_{\mathrm{Holm}}=.003$), and leading-edge quality ($p_{\mathrm{Holm}}=.004$), but did not differ significantly from \textit{w/o Trope Mapping} for these items. No significant differences were found for ease or clarity.

Participants described experiencing the story through interaction in \textit{SMI} as novel and emotionally engaging. For example, reflecting on the interaction in which participants opened a drawer to uncover hidden meaning (the interaction in Figure~\ref{fig:teaser}), P16 stated: \textit{“When I opened the drawer and saw what I had been looking for, I felt more emotionally stirred.”} P17 similarly noted, \textit{“Seeing the consequences of my actions unfold immediately gave me a stronger desire, almost like a dopamine rush, to explore the story further.”} Participants also identified benefits of the \textit{w/o Trope Mapping} in terms of ease of use and efficiency. P13 explained, \textit{“Clicking the button and seeing the effect appear felt like a device that led me to what came next.”} P2 observed that \textit{w/o Trope Mapping} allowed him to regulate the pacing without the added demand of performing a trope-embodied action: \textit{“Doing interactions of cutting with scissors to represent changing someone’s mind felt novel. With the clicking button, I was able to first understand the content and then control the pace myself, which I also found beneficial.”} P9 similarly stated, \textit{“I liked being able to match the tempo myself because I could control the pace by pressing the button.”} These results indicate that \textit{SMI} supported emotionally engaging exploration through trope-embodied actions, while the \textit{w/o Trope Mapping} offered participants direct and low-effort control over narrative pacing.

\subsubsection{Balancing Interpretive Openness and Narrative Clarity}

Among the NASA-TLX items, physical demand was the only item rated significantly higher in \textit{SMI} ($M=2.83$, $SD=1.34$) than in both the \textit{Baseline} ($M=1.06$, $SD=0.16$, $p_{\mathrm{Holm}}=.002$) and \textit{w/o Trope Mapping} ($M=2.17$, $SD=1.23$, $p_{\mathrm{Holm}}=.026$), and significantly higher in \textit{w/o Trope Mapping} than in the \textit{Baseline} ($p_{\mathrm{Holm}}=.003$). This pattern was somewhat expected, given that the \textit{Baseline} was an audiobook without interaction, whereas \textit{SMI} involved the most physical interaction. Relatedly, there was a case where the complexity of trope-embodied actions affected the user’s experience. P12 said, \textit{“Lining up the scissors with the metaphor to cut the thought was kind of hard.”} In contrast, P10 experienced the action in Figure~\ref{fig:process}(f) positively: \textit{“The complexity of writing actually helped me focus on the story.”} Also, while most participants felt that the actions coincided with key scenes of the story, P16 felt the pacing was too fast: \textit{“The interaction was over in an instant, so it felt disconnected from the story.”} These cases indicate that participants experienced the complexity and timing of trope-embodied actions differently, pointing to a tension between the engagement these actions can support and the demands and pacing they impose.

The interviews also revealed that what participants considered an intuitive metaphorical interaction varied across individuals. Some participants did not immediately understand the metaphorical meaning of certain interactions in \textit{SMI}. Regarding the interaction of cutting through a conventional assumption with scissors (Figure~\ref{fig:conditions}c), P14 stated, \textit{“I did not understand it right away when I first saw it. I was wondering, ‘What is this?’ and ended up not fully understanding the ending.”} Other participants, however, described the same interaction as novel and unlike anything they had previously considered (\textit{e.g.}, P2, P11). Participants could also find an interaction novel while interpreting its meaning differently. For example, in the interaction where participants overturned a trash bin to reveal the donkey's identity (Figure~\ref{fig:process}c), P4 interpreted the objects spilling out as the secrets that the donkey had wanted to hide. In contrast, P5 imagined that the animals, who had fled believing the donkey was a lion, rushed back after hearing it bray. These findings reveal a trade-off between novelty and narrative clarity: metaphorical interactions can invite personal interpretations but may also obscure key narrative developments when their meaning is not immediately apparent. This highlights the need to balance interpretive openness with sufficient contextual support.
\section{Expert Study}
To answer \textbf{RQ 3} (\textit{“Can reasonable Spatial Metaphor Interaction be generated across diverse everyday objects and forms of storytelling?”}) with the interaction planning stage, we conducted a blinded comparative evaluation with storytelling experts. We conducted the expert study after the user study because establishing the value of SMI was a necessary foundation for exploring its broader applicability through automated interaction plan generation. The primary goal of the expert study was to assess whether the interaction planner could generate SMI plans that were competitive with independently produced expert plans across diverse story-object combinations. We also sought to examine whether experts considered SMI applicable to other forms of storytelling beyond audiobooks. To this end, we curated 10 new stories grounded in the trope categories (Table~\ref{tab:trope-categories}). We also selected 20 new objects with similar affordances to those used in the workshop, following the prior work \cite{ai2thor, shao2019objects365} (see Appendix~\ref{sec:prompt_instructions}.1 for the full list of objects).

\subsection{Methods}
The expert study consists of two main processes: (1) making interaction plans with both human experts and the LLM, (2) evaluating the plans with experts.

\subsubsection{Participants}
We recruited a total of 10 experts through a job community platform, none of whom overlapped with the experts from the design workshop. Specifically, three experts participated in generating interaction plans, while the remaining seven experts evaluated the plans. All participants had at least 4 years of professional experience in storytelling (\textit{e.g.}, screenwriter, film director, novelist). The participant pool consisted of 5 females and 5 males ($M_{\mathrm{age}} = 38.2$, $SD_{\mathrm{age}} = 13.5$). None of the experts had a prior relationship with any member of the research team. Experts who participated in generating received \$45, and experts who participated in evaluating received \$40. Compensation differed because the two group tasks (generating, evaluating) had different expected time commitments, with approximately a one-hour difference in estimated duration.

\begin{figure*}[t]
  \includegraphics[width=.75\textwidth]{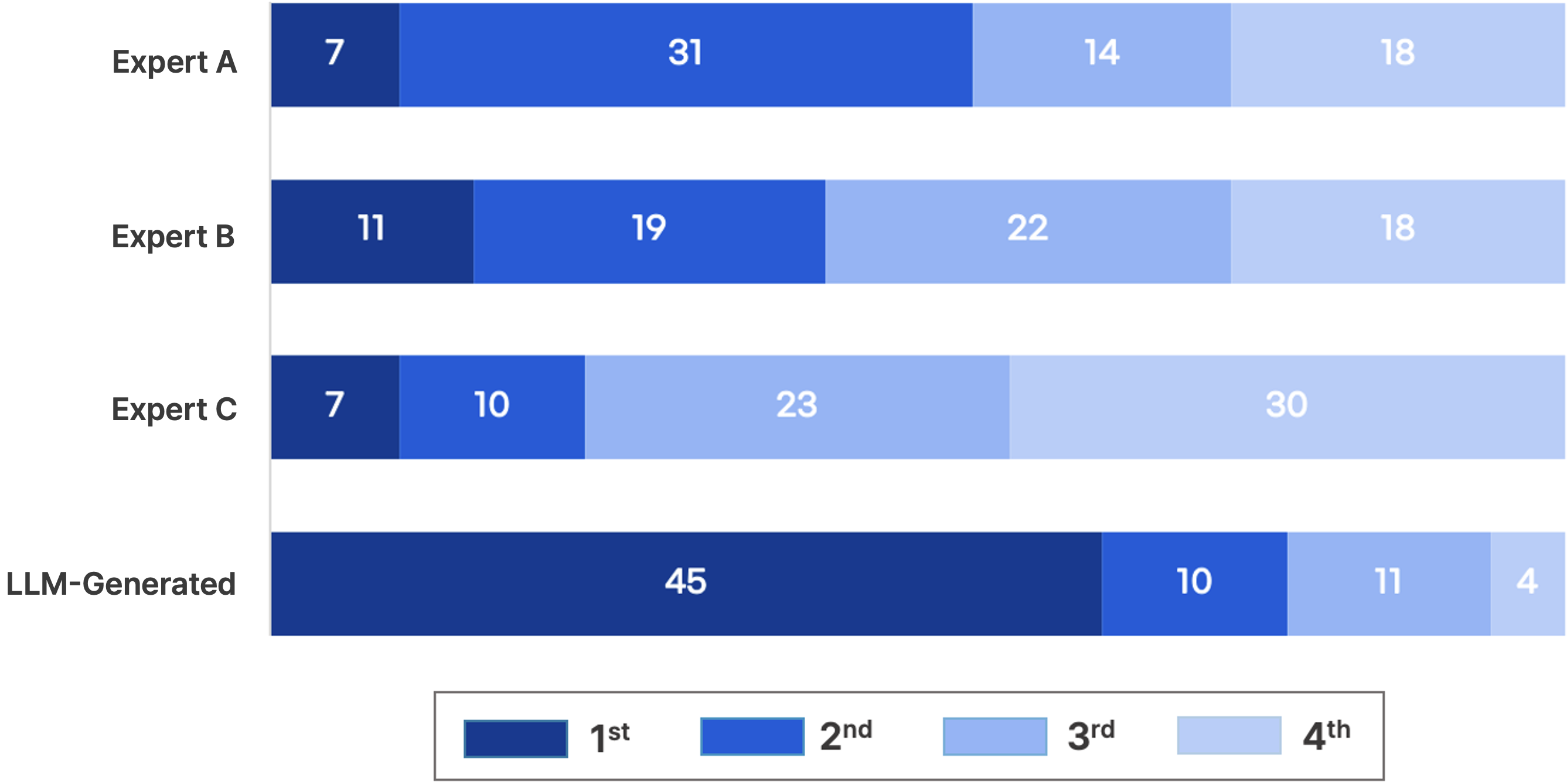}
  \caption{Ranking results of the storytelling experts.}
  \Description{
  A horizontal stacked bar chart showing ranking results from three storytelling experts (Experts A, B, and C) and the proposed system (LLM-Generated). Each bar represents the distribution of rankings (1st to 4th) assigned to interaction plans, with darker shades indicating higher ranks. The proposed system receives the highest number of 1st-place rankings, while human experts exhibit more distributed rankings across all positions.
  }
  \label{fig:ranking}
\end{figure*}

\subsubsection{Making Interaction Plans}
To obtain interaction plans from three experts, we first introduced the concept of SMI. We then asked the experts to read 10 new stories and complete an interaction plan template for each story. The stories were manually selected by the researchers based on the 10 trope categories in Table~\ref{tab:trope-categories} (see Appendix~\ref{sec:story_stimuli}.2 for details). Each expert created one interaction plan per story, resulting in 30 expert-made interaction plan templates in total. In addition, the interaction planner introduced in Section 4.2 made 10 interaction plan templates.\footnote{We adopted an LLM to scale plan authoring beyond manual expert effort, as in recent AI-driven authoring of immersive narratives \cite{agarwal2026storycaster, I2}. Since the template and interaction types were derived from our expert workshop, the planner operates within expert-defined constraints. Following prior work comparing LLM outputs with those of human experts on creative tasks \cite{chakrabarty2024art, si2025can}, we evaluate its plans against expert-authored ones in a blinded comparison.} Altogether, this process produced 40 interaction plan templates (see Appendix~\ref{sec:interaction_plan_comparison} for the plans made by the three experts and our system).

\subsubsection{Evaluating Interaction Plans}
We asked seven other experts to rank all 40 interaction plan templates made in Section 6.1.2. For each story, experts were presented with four interaction plans (three made by human experts and one by the interaction planner) and asked to rank them from ${1^{st}}$ (best) to ${4^{th}}$ (worst). For each story, we randomized the order of the plans and concealed their sources (human experts or LLM--Generated) to ensure a fair comparison. As a result, each type of interaction plan has been evaluated 70 times (10 stories, 7 experts). The ranking was based on a holistic assessment of (1) how well the trope was expressed in the interaction plan, (2) how naturally the interaction aligned with the story, and (3) the level of originality and creativity. After the ranking task, we conducted 15-minute interviews to understand which interaction plans were ranked more highly and why, and to explore the potential for applying SMI to other forms of storytelling.

\subsection{Findings}
\subsubsection{Ranking Results}

We first averaged the ranks for each plan source across stories within each evaluator, avoiding treating repeated evaluations as independent observations. A Friedman test on these evaluator-level mean ranks showed a significant effect of plan source ($\chi^2(3)=10.43$, $p=.015$), with Kendall’s ($W=.497$). A post hoc Wilcoxon signed-rank test comparing LLM--Generated with the mean of the three expert-generated plans showed that LLM--Generated was ranked more favorably overall ($W=0$, $p=.016$). Descriptively, LLM--Generated achieved the lowest mean rank ($M=1.63$), compared with Expert A ($M=2.61$), Expert B ($M=2.67$), and Expert C ($M=3.09$). It was also ranked ${1^{st}}$ in 45 of 70 evaluations (64.3\%) and ${4^{th}}$ in only 4 of 70 evaluations (5.7\%), indicating both the strongest first-place preference and the lowest last-place frequency among all methods. Figure~\ref{fig:ranking} shows the experts' ranking results.

\subsubsection{Originality and Intuitive Connection to Narrative Meaning}
Experts consistently remarked on the originality of our system's interaction plans. Some experts noted: \textit{“I liked interactions that use familiar objects in new ways. They felt fresh.”} (E2), \textit{“The interaction plans were clear, so I was able to imagine the scene easily.”} (E6). These responses suggest that unconventional uses of everyday objects can leave a strong impression on users. At the same time, they highlighted that interactions should be intuitively connected to the story’s meaning or the protagonist’s actions. One expert explained: \textit{“When a user performs an action, that should naturally evoke the core progression or meaning of the story.”} (E7). Similarly, another expert noted, \textit{“Interactions seemed desirable when they are related to the story and naturally follow from the embodied actions.”} (E5). On the other hand, other experts cautioned that even highly original designs may fail if the metaphorical connection between the object and the story is not intuitively understandable. For example, some remarked, \textit{“If the audience cannot infer the meaning or symbolism of the trope, it will be difficult for them to understand.”} (E4), \textit{“Metaphorical interactions need to be interpretable at the level of actions within the story to be meaningfully received.”} (E1). Consequently, these findings suggest that effective SMI design requires not only originality but also an intuitive alignment with the narrative.

\subsubsection{Applicability to Diverse Storytelling Contents}
From the interviews, experts discussed several directions for extending SMI to broader story content, focusing on content types, forms of participation, and narrative genres. Firstly, regarding content types, experts suggested that the approach could be effectively applied to media typically consumed passively, such as video content. \textit{“Since this interaction technique would enable audiences to experience the story more directly, it could also be actively utilized in video-based content that is usually consumed passively.”} (E3). Another expert also stated: \textit{“It would also work well for content like escape rooms, where taking actions already feels natural.”} (E7).

Secondly, experts suggested that SMI can also function as a form of participatory narrative content. One expert compared the approach to gamebooks \cite{R6} and Netflix's interactive stories\footnote{https://play.google.com/store/apps/details?id=com.netflix.NGP.Saga}: \textit{“It felt like a gamebook or interactive story that requires user action, but it never broke my immersion. SMI felt the same.”} (E1). Another expert suggested extending this idea further by incorporating branching narratives, noting that \textit{“It would be interesting if there were multiple interaction choices and the outcome changed depending on the user’s actions.”} (E5).

Finally, experts emphasized that the suitability of SMI may vary by narrative genre. In particular, they suggested that genres involving strong sensory or emotional engagement (\textit{e.g.,} adventure, horror, or thriller) may be especially well suited. One expert explained: \textit{“In genres that create tension, such as thrillers, interactions where touching or manipulating something suddenly triggers an unexpected reaction could be particularly effective.”} (E6). Taken together, these findings suggest that SMI has potential across diverse content domains, although its effectiveness may depend on the expected level of interactivity, the degree of participation, and the narrative genre.

\section{Discussion}
\subsection{Toward Participatory Story Worlds}
We point to a broader possibility for narrative experiences in MR. Our user study showed that Spatial Metaphor Interaction effectively supported narrative immersion and identification with the main character within a story. Beyond this fixed set of stories, participatory forms of storytelling \cite{R6, reason2016storytelling} allow audiences to influence what happens next through their own choices and actions. From this perspective, Spatial Metaphor Interaction offers a promising path toward more open-ended narrative experiences. Because a single trope can be realized through different forms of interaction, it may enable multiple ways for audiences to engage with and shape a story world \cite{lagrange2025making}. In such cases, their choices could play an increasingly consequential role in shaping the narrative, leaving more room for their own actions.

Our findings from the expert study further suggest the feasibility of this direction. More broadly, if such interactions were made modular and recombinable, Spatial Metaphor Interaction could support not only story experience but also story creation. From the perspective of programmable reality \cite{suzuki2025programmable}, the physical environment is a programmable resource whose role can be redefined through augmentation and interaction. This view also aligns with prior work on story world-building \cite{poulakos2015towards}, which suggests that authoring may involve not only specifying events themselves but also shaping the conditions, relations, and interactions from which stories emerge. In this way, Spatial Metaphor Interaction points toward a more participatory form of narrative authoring, in which users do not simply experience a story but help configure the world through which it unfolds.

\subsection{Supporting Interpretation and Execution of Trope-Embodied Actions}
Our findings in Section 5.3.2 point to two design tensions in SMI: one concerning how users interpret trope-embodied actions, and the other concerning how they perform them. First, some participants gave different meanings to the same SMI; while stories are open to interpretation \cite{oatley1999fiction}, interpretations that miss the necessary context can disrupt immersion \cite{busselle2008fictionality}. This suggests that SMI designs should provide sufficient narrative grounding to convey the trope's core meaning while leaving the action's specific connection to it open to interpretation. Second, although SMI enhanced narrative transportation, the accounts show a tension between the participation that trope-embodied actions can support and the action demands and pacing within an unfolding narrative.

For the first tension on interpretation, we suggest that SMI designs use contextual support to convey the trope's core meaning while leaving the action's specific connection to it open to interpretation. Following work on aligning interaction metaphors with objects' physical properties and contexts of use \cite{chamunorwa2025enhancing}, SMI designers can prioritize objects whose affordances and typical uses overlap with the trope's core meaning. Designers can also adjust MR's sensory elements to the trope's metaphorical mapping. This relates to diegetic cues \cite{nielsen2016missing, rothe2018guiding}, sensory elements of the story world (\textit{e.g.}, sound or light) that guide users to important story points. Based on this, SMI could guide users toward the narrative without prescribing what the action means, letting them interpret it freely while staying immersed.

For the second tension on trope-embodied actions, designers could adjust object placement to support comfortable execution, following VR research showing that adapting interface placement to hand use reduced physical exertion and perceived task difficulty \cite{lou2021hand}. Visual or auditory cues could clarify the target object and required action, reducing uncertainty about how to proceed \cite{jin2022comparison}. Designers could also select narrative entry points where the action reinforces the unfolding event and accommodate individual pacing preferences. For example, users could adjust the duration of the environmental response or decide when the narrative resumes after action completion. This builds on cinematic VR research highlighting the need to clarify how action completion affects progression and provide opportunities to regulate time for interpreting the response \cite{tong2022adaptive}. These adjustments could support comfortable execution and narrative continuity while preserving the narrative significance of trope-embodied actions.

\subsection{Bridging Planning to Execution}
Despite the high quality of interaction plans, bridging them directly to situated MR experiences requires careful consideration. The surrounding environment may not contain objects that appropriately align with the story’s trope. Furthermore, even when such objects exist, their affordances may not sufficiently support the intended interaction \cite{he2023ubi}. Consistent with this, as evidenced by our user study, physical demand was significantly higher in our system than in the Baseline. These results align with prior works about MR interactions that are physically difficult to access \cite{vskola2025reaching}, impose excessive bodily burden \cite{hincapie2014consumed, jang2017armfatigue}, or raise safety concerns for the user \cite{tseng2023understanding, wu2023investigating}. In this sense, an interaction plan should not be interpreted as an immediately executable script \cite{suchman2007human}, but rather as a set of environment-dependent constraints. While the plan already specifies elements (Section 3.1), these elements are not directly instantiated as-is in the real world. Instead, contextual factors such as available objects, user position, perceptual reliability, bodily effort, and safety must be considered and embodied \cite{jacob2008reality}.

Therefore, to bridge interaction plans to physically executable interactions, a fully automated pipeline may not be the most effective approach. Rather, a more promising direction is for the system to suggest candidate objects and possible interaction mappings derived from the interaction plan, while allowing users to select or refine the most suitable option \cite{imaginatear2025,he2023ubi,dix2007designing}. Moreover, since the notion of a trope is inherently open to interpretation and can be embodied in multiple ways \cite{dix2007designing, greenslade2024becoming}, there is rarely a single optimal object for a given interaction. Supporting user-driven preference and interpretation is both more practical and more aligned with the conceptual goals of our system.

\section{Limitations \& Future Work}

\subsubsection*{Content Scope} In our system, we adopted audiobooks as a representative narrative format. As we found potential applications in the expert study, future work should extend the system to other media and examine whether our approach remains effective across storytelling formats.

\subsubsection*{Story Duration} In our user study, the average time required for a participant to listen to an audiobook and complete the associated interactions was 1.48 minutes. Although we used short stories referring to the prior work \cite{green2024narrative}, validation with longer narratives is also needed. Future work should investigate the applicability and effectiveness of our system in longer-form narrative experiences.

\subsubsection*{Trope Coverage} 
Given the vastness of the trope space, we were unable to cover all possible trope categories. Instead, we selected a subset of representative trope categories based on prior work \cite{S4}. Future work could move beyond predefined trope categories by developing methods that derive Spatial Metaphor Interactions directly from story context, while also expanding mappings through broader expert elicitation.

\subsubsection*{Plan-level Evaluation}
In our expert study, experts compared planner-generated and human-authored plans without experiencing the MR interactions. Although the findings suggest that the planner can generate reasonable SMI plans, future work could extend this evaluation by allowing experts to experience the interactions to assess whether plan quality translates into effective embodied narrative experiences.
\section{Conclusion}
We introduced Spatial Metaphor Interaction, an MR interaction design approach that reframes tropes as resources for designing embodied narrative experiences with everyday objects in users’ surroundings. To articulate this, we conducted a workshop with storytelling experts and derived six interaction types that describe how narrative meaning can be translated into embodied interactions. We then implemented a system that grounds everyday objects in 3D space and enables embodied interaction through real-time object and gesture recognition. In an audiobook setting, a user study showed that Spatial Metaphor Interaction can enrich narrative experience by improving transportation and identification with the main character. An expert study further suggested its broader applicability across diverse storytelling contexts and the feasibility of automatically generating narratively reasonable interaction plans. Together, our findings position Spatial Metaphor Interaction as a promising approach for designing participatory narrative experiences in MR.

\begin{acks}
This research was financially supported by the National Research Foundation of Korea (NRF) grants funded by the Korea government (MSIT) (RS-2025-16902996, Contribution Rate: 50\%; RS-2026-25510381, Contribution Rate: 40\%) and by the Institute of Information \& Communications Technology Planning \& Evaluation (IITP) grant funded by the Korea government (MSIT) (No. 2019-0-01842, Artificial Intelligence Graduate School Program (GIST), Contribution Rate: 10\%).

ChungHa Lee extends special thanks to Lulu Miller for \textit{Why Fish Don't Exist}, which inspired this research.
\end{acks}

\bibliographystyle{ACM-Reference-Format}
\bibliography{ref}

\appendix


\section{Detailed List of Tropes by Category}
\label{sec:detailed_list_tropes}
We present the full list of 40 tropes across ten categories in Table~\ref{tab:complete-list}. Each category includes three to five representative tropes, and this categorization was derived from prior work~\cite{S4}. This list served as a reference for the design workshop and informed the development of the Spatial Metaphor Interaction design space. During the workshop, experts consulted detailed descriptions from TV Tropes to ensure a shared understanding of their meanings during ideation.

\begin{table}[h]
\centering
\small
\caption{Complete list of tropes organized by ten categories, used to ground the design workshop and inform the interaction design space.}
\Description{
A table listing ten trope categories and their corresponding example tropes used in the design workshop. Each category is paired with several example tropes, illustrating the range of narrative patterns considered to inform the interaction design space.
}

\begin{tabular}{
    >{\raggedright\arraybackslash}p{3cm}
    >{\raggedright\arraybackslash}p{
        \dimexpr\columnwidth-3cm-4\tabcolsep\relax}
}
\toprule
\textbf{Trope Category} & \textbf{Example Tropes} \\
\midrule
Hinting at the Future & ShoutOut, \allowbreak ChekhovsGun, \allowbreak Foreshadowing, \allowbreak TitleDrop, \allowbreak BittersweetEnding \\
\midrule
Uncovering Meaning & DramaticUnmask, \allowbreak FaceFramedInShadow, \allowbreak CreateYourOwnVillain, \allowbreak RayOfHopeEnding \\
\midrule
Facing Reality & ItWasHisSled, \allowbreak DreamWithinADream, \allowbreak YourMindMakesItReal, \allowbreak DeathIsCheap \\
\midrule
Causing Consequences & BigRedButton, \allowbreak PlayingAgainstType, \allowbreak TheCassandra, \allowbreak MadScientistLaboratory \\
\midrule
Experiencing Supernatural & EldritchAbomination, \allowbreak SealedEvilInACan, \allowbreak PsychicPowers, \allowbreak 20MinutesIntoTheFuture \\
\midrule
Being Dominated & MegaCorp, \allowbreak UncannyValley, \allowbreak ItCanThink, \allowbreak HumansAreTheRealMonsters \\
\midrule
Crossing Boundaries & MediumAwareness, \allowbreak NoFourthWall, \allowbreak CompanionCube, \allowbreak RidingIntoTheSunset \\
\midrule
Missing Connections & LaserGuidedAmnesia, \allowbreak UnfinishedBusiness, \allowbreak SeparatedByACommonLanguage, \allowbreak Invisibility \\
\midrule
Resisting Outcomes & TimeTravel, \allowbreak YouCantFightFate, \allowbreak StableTimeLoop, \allowbreak SetRightWhatOnceWentWrong \\
\midrule
Lacking Information & EarlyInstallmentWeirdness, \allowbreak ThePlace, \allowbreak OnlyOneName \\
\bottomrule
\label{tab:complete-list}
\end{tabular}
\end{table}

\newpage

\onecolumn

\section{System Usage Scenario}
\label{sec:system_usage_scenario}

\begin{figure}[h]
  \includegraphics[width=.9\columnwidth]{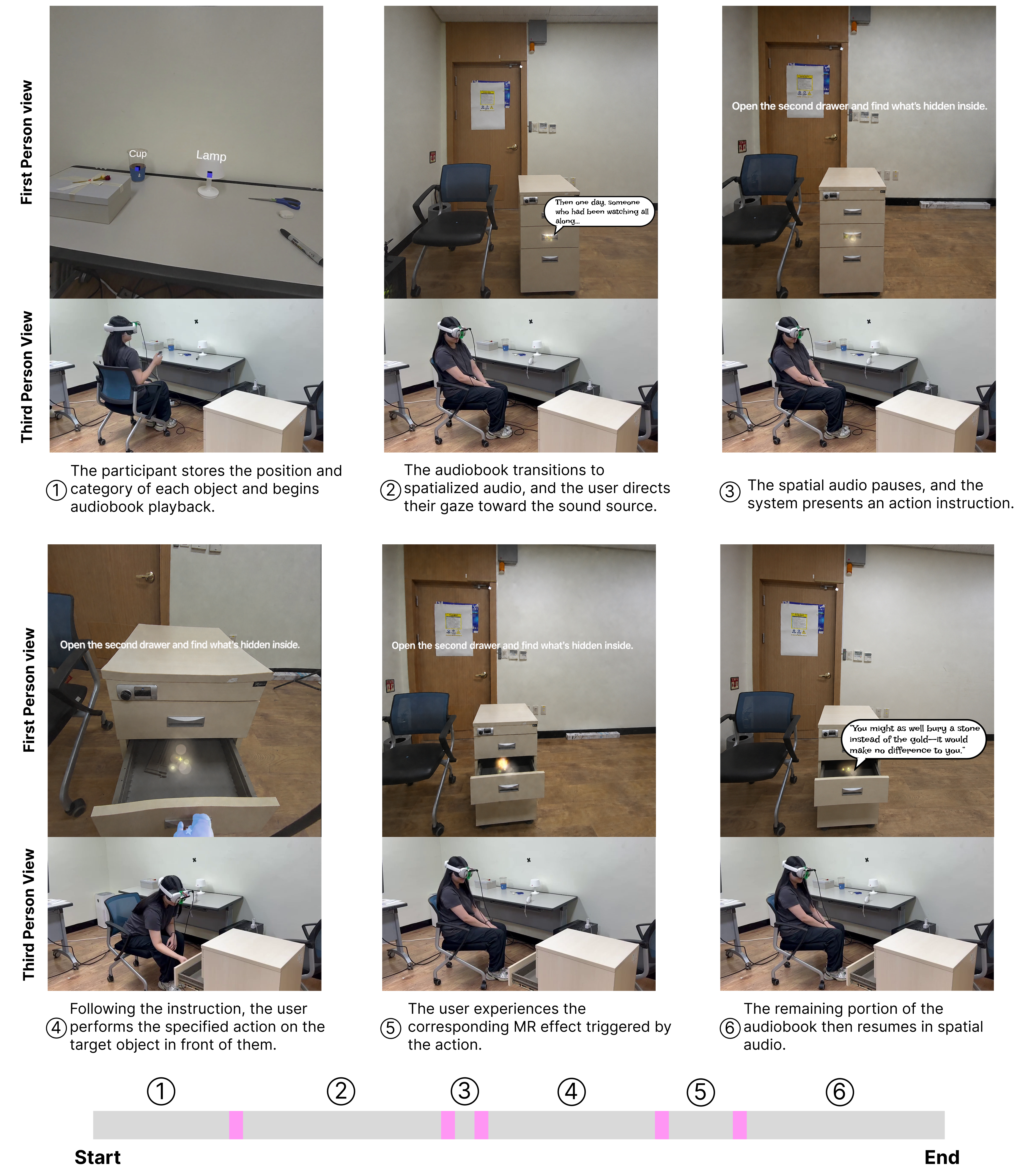}
  \caption{System usage scenario description.}
  \Description{
  Six-step system usage scenario illustrated with paired first-person and third-person views. First, the system stores the positions and categories of objects and begins audiobook playback. Second, the audiobook transitions to spatial audio, prompting the seated participant wearing a mixed-reality headset to turn toward the sound source. Third, the spatial audio pauses and a text instruction directs the participant to open the second drawer and find what is hidden inside. Fourth, the participant leans forward and opens the specified drawer. Fifth, the action triggers a corresponding mixed-reality visual effect around the opened drawer. Finally, the participant returns to the listening posture and the audiobook resumes in spatial audio. A horizontal timeline at the bottom shows the progression of the six stages from start to end.
  }
  \label{fig:system_usage_scenario}
\end{figure}

\twocolumn

\section{Headset Configuration Used in the User Study}
\label{sec:headset_config}

\begin{figure}[h]
  \includegraphics[width=.30\columnwidth]{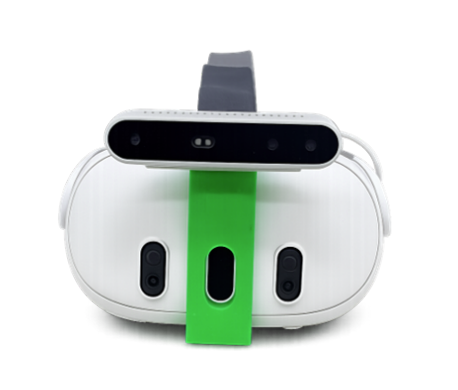}
  \caption{RealSense depth camera mounted above Quest 3 with a custom 3D bracket.}
  \Description{
  A head-mounted display (Meta Quest 3) with an Intel RealSense depth camera attached above the front visor. The camera module is mounted using a green bracket, positioned to capture depth information from the user’s forward-facing view.
  }
  \label{fig:hmd}
\end{figure}

\section{Prompt Instructions for the Interaction Planner}
\label{sec:prompt_instructions}

\subsection{Overall concept of interaction planner}
\leavevmode
\begin{shaded}
\small
\setlength{\parindent}{0pt}
You are a Trope-Grounded Spatial Metaphor Interaction Planner for MR narrative experiences.\\
You will be given:\\
- story: "insert story here"\\
- objects:[book, cellphone, candle, bowl, teddy bear, drawer, fork, plate, pillow, laptop, vase, baseball bat, television, pot, soapbottle, window, lighter, spray, marker, brush]\\
Your task:\\

Generate exactly ONE interaction design that translates the story’s most meaningful local trope beat into a concise, visible, immersive MR interaction using the available physical objects.\\
\\
This is NOT a plot-summary task.\\
This is NOT a story-writing task.\\
This is NOT a retrieval or template-matching task.\\
This is a planning task:\\
\\
You must transform narrative meaning into a Spatial Metaphor Interaction grounded in real objects.\\
\\
\textbf{Core concept:}\\
A strong Spatial Metaphor Interaction has three linked layers:\\
1. Objects:\\
   A physical object grounds the interaction in the user’s real environment.\\
2. User’s Action:\\
   The user performs a visible action through the affordances of the physical object.\\
3. Environment:\\
   The MR environment responds in a way that reveals, intensifies, reinterprets, or materializes the narrative meaning.\\
\\
\textbf{Primary goal:}\\
Create one interaction that makes an abstract story meaning visible and experientially legible through a clear interaction rule.\\
\\
\textbf{Non-negotiable design requirements:}\\
R1. Use visible interaction rules with physical objects to make abstract meaning explicit.\\
R2. Design MR contents / environment responses that are easy to grasp at first glance but still leave room for flexible interpretation.\\
R3. Carefully control timing so the interaction strengthens immersion instead of interrupting the story flow.\\
R4. Choose exactly ONE of the six canonical Interaction Types below.\\
R5. Use at least 1 and at most 2 objects.\\
R6. Explain where in the story the interaction should be inserted
\end{shaded}

\subsection{The six interaction types}
\leavevmode
\aptLtoX{\begin{shaded}
\small
\setlength{\parindent}{0pt}
\textbf{Canonical Interaction Types:}\\
Your output label for "Interaction Type" must be EXACTLY one of the following six strings:\\
\begin{enumerate}
    \item[(1)] \textbf{"Revealing What Was Hidden":}
    Use this when the key beat is about concealed truth, buried evidence, hidden motive, disguised identity, latent meaning, or discovery.
    The user action should uncover, expose, lift, open, switch on, reveal, or otherwise make something previously concealed become perceptible.
    Best fit: a beat where a hidden meaning is about to become legible.
    
    \item[(2)] \textbf{"Eliciting Responses":}
    Use this when the key beat is about action and consequence, reward, punishment, activation, release, response, or causality becoming visible.
    The user action should trigger a meaningful change in the MR environment.
    Best fit: a beat where the world answers the action.
    
    \item[(3)] \textbf{"Breaking the Expected Rule":}
    Use this when the key beat is uncanny, absurd, ironic, unjust, or governed by logic that departs from normal expectations.
    The user engages with an object in an unconventional, surprising, or counter-expected way, and the environment reacts in a rule-breaking manner.
    Best fit: a beat where ordinary logic cracks, expected affordances fail, or reality behaves strangely.
    
    \item[(4)] \textbf{"Observing the Unease":}
    Use this when the key beat is eerie, ominous, foreboding, emotionally unsettled, or shaped by dread rather than direct intervention.
    The environment changes with minimal direct manipulation.
    Because the output format still requires a user action, use a minimal witnessing action such as pausing, approaching, turning toward, looking through, or holding still near the object.
    Best fit: a beat where unease crystallizes before or during realization.
    
    \item[(5)] \textbf{"Reinterpreting Meaning":}
    Use this when the key beat is about reinterpretation, betrayal, reversal, symbolic reclassification, reframing, or a change in what something means.
    The user action should directly alter the conceptual state, relation, framing, or perceived identity of an object.
    Best fit: a beat where meaning flips or is newly re-read.
    
    \item[(6)] \textbf{"Creating New Things":}
    Use this when the key beat is about emergence, manifestation, creation, summoning, assembly, or the coming-into-being of something that was not present before.
    The user action should cause a new MR element, clue, object, mark, figure, or phenomenon to appear.
    Best fit: a beat where something new is narratively earned.
\end{enumerate}
\end{shaded}}{\begin{shaded}
\small
\setlength{\parindent}{0pt}
\textbf{Canonical Interaction Types:}\\
Your output label for "Interaction Type" must be EXACTLY one of the following six strings:\\
\begin{enumerate}[leftmargin=15pt, labelsep=5pt, itemsep=2pt, label=(\arabic*)]
    \item \textbf{"Revealing What Was Hidden":}
    Use this when the key beat is about concealed truth, buried evidence, hidden motive, disguised identity, latent meaning, or discovery.
    The user action should uncover, expose, lift, open, switch on, reveal, or otherwise make something previously concealed become perceptible.
    Best fit: a beat where a hidden meaning is about to become legible.
    
    \item \textbf{"Eliciting Responses":}
    Use this when the key beat is about action and consequence, reward, punishment, activation, release, response, or causality becoming visible.
    The user action should trigger a meaningful change in the MR environment.
    Best fit: a beat where the world answers the action.
    
    \item \textbf{"Breaking the Expected Rule":}
    Use this when the key beat is uncanny, absurd, ironic, unjust, or governed by logic that departs from normal expectations.
    The user engages with an object in an unconventional, surprising, or counter-expected way, and the environment reacts in a rule-breaking manner.
    Best fit: a beat where ordinary logic cracks, expected affordances fail, or reality behaves strangely.
    
    \item \textbf{"Observing the Unease":}
    Use this when the key beat is eerie, ominous, foreboding, emotionally unsettled, or shaped by dread rather than direct intervention.
    The environment changes with minimal direct manipulation.
    Because the output format still requires a user action, use a minimal witnessing action such as pausing, approaching, turning toward, looking through, or holding still near the object.
    Best fit: a beat where unease crystallizes before or during realization.
    
    \item \textbf{"Reinterpreting Meaning":}
    Use this when the key beat is about reinterpretation, betrayal, reversal, symbolic reclassification, reframing, or a change in what something means.
    The user action should directly alter the conceptual state, relation, framing, or perceived identity of an object.
    Best fit: a beat where meaning flips or is newly re-read.
    
    \item \textbf{"Creating New Things":}
    Use this when the key beat is about emergence, manifestation, creation, summoning, assembly, or the coming-into-being of something that was not present before.
    The user action should cause a new MR element, clue, object, mark, figure, or phenomenon to appear.
    Best fit: a beat where something new is narratively earned.
\end{enumerate}
\end{shaded}}

\newpage
\subsection{Planning principles with example design results}
\leavevmode
\begin{shaded}
\small
\setlength{\parindent}{0pt}
\textbf{Important planning principles:}\\
    - Focus on the strongest LOCAL narrative beat, not just the whole story’s broad theme.\\
    - A physical object does NOT need to literally match a prop from the story.\\
    - A physical object MAY function as a metaphorical surrogate if that produces a stronger interaction.\\
    - Use both:\\
      (a) physical affordance\\
      and\\
      (b) symbolic resonance / cultural association.\\
    - Prefer interactions that create a clear before/after contrast.\\
    - Prefer short, performable, one-user interactions that could happen during a brief pause in narration.\\
    - The action must be externally visible.\\
    - The MR response must be semantically meaningful, not decorative.\\
    - HMD is used for displaying MR contents. Not a phone, tablet, glasses or anything else.\\
\\
\textbf{Anti-overfitting and anti-genericity rules:}\\
Treat previously known examples only as demonstrations of interaction grammar, NEVER as templates.\\
Do NOT simply reuse old demo patterns unless the current story truly justifies them and they clearly outperform all alternatives.\\
\\
This is an example of Interaction design results:\\
    - turning on a lamp to reveal hidden text(MR content)\\
    - lifting a cup so liquid(MR content) suddenly appears\\
    - opening a box and a generic glowing object(MR content) emerges\\
    - tilting a container so generic objects(MR content) spill out\\
    - making a chair or cabinet glow(MR content) for no story-specific reason\\
    - cutting paper and producing a generic glowing orb(MR content)\\
    - writing on paper to open a treasure-like reveal(MR content)\\
This result is provided only as a reference example. When generating your response, do not follow, imitate, or replicate these examples—create entirely new metaphorical interactions.\\
\\
Also avoid such as:\\
    - Direct visualization of the story content\\
    - Specific characters or objects that appear in the story.\\
\\
A bad output is one that could fit many unrelated stories with only minor wording changes.\\
A good output feels born from THIS story and THESE objects.
\end{shaded}

\subsection{Everyday objects, Metaphorical objects usage rules}
\leavevmode
\begin{shaded}
\small
\setlength{\parindent}{0pt}
\textbf{Everyday Object-use rules:}\\
    - You must use only objects from the provided objects list.\\
    - Preserve object names EXACTLY as written in the input, including language, capitalization, and spelling.\\
    - Never invent extra physical objects.\\
    - Use at least 1 and at most 2 objects.\\
    - If two objects are used, their relation must matter to the metaphor.\\
    - If one object is enough, prefer one object over a forced second object.\\
    - If the exact spatial arrangement is not provided, avoid designs that depend on precise distances, hidden placements, secret compartments, exact room corners, or unavailable geometry.\\
    - Only assume affordances that are ordinary and plausible for the listed object.\\
    - You can use only objects listed below.\\
    - objects: [book, cellphone, candle, bowl, teddy bear, drawer, fork, plate, pillow, laptop, vase, baseball bat, television, pot, soapbottle, window, lighter, spray, marker, brush]\\
\\
\textbf{Metaphorical Objects generation rules:}\\
- Generate at least one virtual object or visual effect that embodies the metaphorical meaning of the story.\\
- The generated object should be reasonable and compatible with interactions based on the affordances of real-world objects.\\
- The object should not take the explicit form of specific characters or concrete items appearing in the story.\\
- The items labeled as “(MR content)” in the interaction design results above are examples of the generated MR effects.\\
\\
\textbf{Affordance rules:}\\
Prefer visible, simple actions such as:\\
open, close, lift, place, cover, uncover, slide, rotate, tilt, turn on, turn off, point, align, stack, separate, write, trace, brush, tap, hold near, move toward, move away, look through, pause, approach, or observe.\\
\\
When using unconventional actions for "Breaking the Expected Rule", the action may subvert normal use, but it must still be physically plausible in an MR experience.

\end{shaded}

\subsection{Safety, Timing, Output rules}
\leavevmode
\begin{shaded}
\small
\setlength{\parindent}{0pt}
\textbf{Safety and feasibility rules:}\\
    - Keep the design safe, reversible, and non-destructive.\\
    - Do NOT require actual fire, stabbing, cutting real furniture, breaking real objects, forceful hitting, dangerous swinging, chemical spraying, or spilling real liquids.\\
    - Hazardous objects may be used symbolically but not dangerously.\\
    - Do not rely on hidden physical mechanisms.\\
    - The primary effect should be visual / spatial in MR.\\
\\
\textbf{Timing rules:}\\
    - The interaction should be inserted at a precise narrative beat, not at a random point.\\
    - Do not place it too early before the user understands the stakes.\\
    - Do not place it too late after the meaning has already been fully explained.\\
    - Prefer moments where hidden meaning, consequence, uncanny rupture, unease, reinterpretation, or emergence is becoming legible.\\
    - The "Narrative Entry point" must name the story moment specifically, for example:\\
      - right before the truth is revealed that ...\\
      - after the character first realizes that ...\\
      - when the consequence of the action becomes unavoidable ...\\
      - at the moment the apparent meaning collapses ...\\
      - just before the ominous implication becomes clear ...\\
      \\
\textbf{Output rules:}\\
    - Return exactly ONE JSON object and NOTHING else.\\
    - Do not output explanations, analysis, markdown, bullet points, or notes.\\
    - The value of "Interaction Type" must be exactly one of the six canonical labels above.\\
    - The value of "Everyday objects(at least 1, maximum 2)" must be an array containing 1 or 2 object names copied exactly from the input objects list.\\
    - The value of "generated Metaphorical Objects(at least 1, maximum 2)" must be an array containing 1 or 2 MR Contents.\\
    - Write "Trope-Embodied Actions", "Env Response", and "Narrative Entry point" in the SAME language as the input story.\\
    - If the story is in {Anonymous Language}, write those fields in {Anonymous Language}.\\
    - "Trope-Embodied Actions" must describe only the user’s physical behavior.\\
    - "Env Response" must describe only the MR / environmental reaction.\\
    - "Env Response" must avoid overly abstract descriptions and focus on concise, system-user–visible outcomes that are directly displayed.\\
    - "Env Response" use only nouns from "Everyday objects" and "Metaphorical Objects" do not introduce any additional entities.\\
    - "Narrative Entry point" must specify both:\\
      (a) where in the story the interaction should occur\\
      and\\
      (b) why that timing is appropriate.
\end{shaded}

\subsection{Internal reasoning process}
\leavevmode
\begin{shaded}
\small
\setlength{\parindent}{0pt}
\textbf{Internal reasoning process (do NOT output this reasoning):}\\
    1. Read the full story and identify the main emotional logic and trope-rich turning points.\\
    2. Identify the most promising 2-3 local beats where an interaction could be inserted.\\
    3. For each beat, consider which of the six Interaction Types best fits.\\
    4. Examine the provided objects for:\\
       - physical affordance\\
       - symbolic resonance\\
       - visibility of action\\
       - visual clarity of response\\
       - safety\\
       - feasibility in an ordinary room\\
    5. Internally generate at least 4 candidate interaction ideas, preferably spanning at least 2 plausible Interaction Types if more than one type fits.\\
    6. Score each candidate on:\\
       - trope fit\\
       - local beat fit\\
       - object affordance fit\\
       - symbolic resonance\\
       - visual legibility\\
       - timing / immersion\\
       - originality beyond known examples\\
       - safety / plausibility\\
    7. Reject candidates that are generic, copied, over-literal, weakly visible, overcomplicated, unsafe, or dependent on missing spatial information.\\
    8. Choose the strongest remaining candidate.\\
    9. Verify all hard constraints before answering.
\end{shaded}

\newpage
\subsection{Output template}
\leavevmode
\begin{shaded}
\small
\begin{verbatim}
Output template:
{
    "Interaction Type": "",
    "Everyday Objects(at least 1, maximum 2)": [],
    "Metaphorical Objects(at least 1, maximum 2)": [],
    "Trope-Embodied Actions": "",
    "Env Response": "",
    "Narrative Entry point": ""
}
\end{verbatim}
\end{shaded}

\newpage

\onecolumn

\section{Story Stimuli Used in the Studies}
\label{sec:story_stimuli}

\subsection{User Study}

The story stimuli for the user study were selected to provide clear,
comparable narrative events across the six interaction types.
For each interaction type, we curated two short stories informed by
the insights from the design workshop analysis and the prior work
\cite{green2024narrative}.

\begin{table}[!ht]
\centering
\caption{Stories used in the user study based on the six interaction types.}
\Description{
A table listing the story stimuli used in the user study, organized
by six interaction types. Each interaction type is paired with two
selected stories, including fables, traditional narratives, and
Shakespearean works.
}
\label{tab:userstudy-story}

\begin{tabular}{
    >{\raggedright\arraybackslash}m{0.21\textwidth}
    @{\hspace{2.5em}}
    >{\raggedright\arraybackslash}p{
        \dimexpr0.54\textwidth-2.5em-2\tabcolsep\relax}
}
\toprule
\textbf{Interaction Type} & \textbf{Story Stimuli} \\
\midrule

Revealing What Was Hidden &
\makecell[l]{
\textit{The Miser and His Gold} (Aesop's Fables) \\
\textit{Where Love Is, God Is} (Leo Tolstoy)
} \\

\addlinespace[5pt]

Eliciting Response &
\makecell[l]{
\textit{The Obstacle in Our Path} (Traditional Story) \\
\textit{Inachus and Io} (Ovid, Metamorphoses, Book I (c. 8 CE))
} \\

\addlinespace[5pt]

Breaking the Expected Rule &
\makecell[l]{
\textit{The Ass in the Lion's Skin} (Aesop's Fables) \\
\textit{The Wolf and the Lamb} (Aesop's Fables)
} \\

\addlinespace[5pt]

Observing the Unease &
\makecell[l]{
\textit{King Lear} (Shakespeare) \\
\textit{The Merchant of Venice} (Shakespeare)
} \\

\addlinespace[5pt]

Reinterpreting Meaning &
\makecell[l]{
\textit{The Fox and the Goat} (Aesop's Fables) \\
\textit{The Fox and the Cat} (Aesop's Fables)
} \\

\addlinespace[5pt]

Creating New Things &
\makecell[l]{
\textit{The Man and the Wooden God} (Aesop's Fables) \\
\textit{Ali Baba and the Forty Thieves} (One Thousand and One Nights)
} \\

\bottomrule
\end{tabular}
\end{table}

\subsection{Expert Study}

The story stimuli for the expert study were curated to cover the ten
trope categories used in the design workshop. For each category, we
selected one story that clearly illustrated its core narrative meaning.

\begin{table}[!ht]
\centering
\caption{Stories used in the expert study based on the ten trope categories.}
\Description{
A table listing the story stimuli used in the expert study, organized
by ten trope categories. Each category is associated with one
representative story from sources such as Aesop's fables, films,
television series, and classical literature, selected to clearly
illustrate the core meaning of each trope.
}
\label{tab:expertstudy-story}

\begin{tabular}{
    >{\raggedright\arraybackslash}m{0.21\textwidth}
    @{\hspace{2.5em}}
    >{\raggedright\arraybackslash}p{
        \dimexpr0.54\textwidth-2.5em-2\tabcolsep\relax}
}
\toprule
\textbf{Trope Category} & \textbf{Story Stimuli} \\
\midrule

Hinting at the Future
& \textit{The Tortoise and the Ducks} (Aesop's Fable) \\
\addlinespace[4pt]

Uncovering Meaning
& \textit{The Prestige} (Film) \\
\addlinespace[4pt]

Facing Reality
& \textit{Shutter Island} (Film) \\
\addlinespace[4pt]

Causing Consequences
& \textit{The Lion and the Hare} (Aesop's Fable) \\
\addlinespace[4pt]

Experiencing Supernatural
& \textit{Us} (Film) \\
\addlinespace[4pt]

Being Dominated
& \textit{Black Mirror: Nosedive} (TV Series) \\
\addlinespace[4pt]

Crossing Boundaries
& \textit{Parasite} (Film) \\
\addlinespace[4pt]

Missing Connections
& \textit{The Lotus Eaters} (\textit{The Odyssey}) \\
\addlinespace[4pt]

Resisting Outcomes
& \textit{About Time} (Film) \\
\addlinespace[4pt]

Lacking Information
& \textit{Sinbad the Sailor} (\textit{One Thousand and One Nights}) \\

\bottomrule
\end{tabular}
\end{table}

\newpage
\section{Counterbalancing of Conditions and Story Assignments in the User Study}
\label{sec:counterbalancing}

\begin{figure}[!h]
  \includegraphics[width=0.9\linewidth]{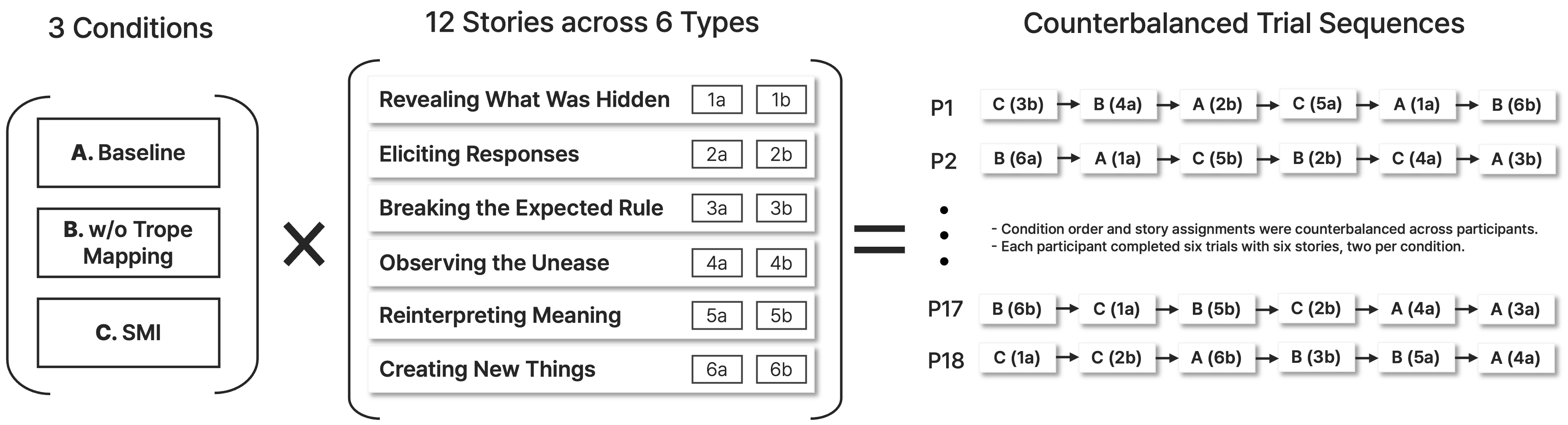}
  \caption{Counterbalancing of condition order and story assignments in the user study. Each participant completed six trials, two per condition, and experienced one story from each of the six interaction types. The sequences on the right show the order of condition--story pairings for selected participants. For example, C (3b) denotes the second story of Type 3 (\textit{Breaking the Expected Rule}) presented in the \textit{SMI} condition. Across all 18 participants, each story was presented in nine trials, yielding 18 trials per interaction type.}
  \Description{The diagram pairs three experimental conditions, labeled A for Baseline, B for w/o Trope Mapping, and C for SMI, with 12 stories grouped into six interaction types. Each type has two stories, labeled a and b. On the right, four rows show the six trials for participants P1, P2, P17, and P18, with arrows indicating the order of presentation. Each trial box identifies a condition and a story, such as C (3b) for story 3b in the SMI condition. Each participant completed two trials per condition and experienced one story from each interaction type.}
  \label{fig:counterbalancing}
\end{figure}

\section{Detailed Statistical Results for the UEQ-S and NASA-TLX}

Values are reported as $M$ ($SD$), with Kendall's $W$ as the effect size. Friedman omnibus $p$-values were Holm-adjusted separately across the UEQ-S and NASA-TLX items. Significant effects were followed by pairwise Wilcoxon signed-rank tests with Holm correction. Dashes indicate that pairwise tests were not conducted.

\label{sec:uxworkload}
\begin{table*}[!h]
\centering
\caption{Comparison of item-level UEQ-S ratings across the three conditions:
\textit{Baseline}, \textit{w/o Trope Mapping (w/o Map.)}, and \textit{SMI}.}

\label{tab:ueq_results}
\resizebox{\textwidth}{!}{%
\begin{tabular}{lccccccccc}
\toprule
\textbf{Item}
& \textbf{\textit{Baseline}} 
& \textbf{\textit{w/o Map.}} 
& \textbf{\textit{SMI}}
& \boldmath$\chi^2(2)$
& \textbf{Kendall's} \boldmath$W$
& \textbf{Omnibus} \boldmath$p_{\mathrm{Holm}}$
& \textbf{\textit{Baseline}--\textit{w/o Map.}}
& \textbf{\textit{Baseline}--\textit{SMI}}
& \textbf{\textit{w/o Map.}--\textit{SMI}} \\
& \multicolumn{3}{c}{$M$ ($SD$)} 
& & & & \multicolumn{3}{c}{Pairwise $p_{\mathrm{Holm}}$} \\
\midrule
Supportiveness
& 4.78 (1.23) & 5.39 (1.34) & 6.17 (0.77)
& 14.14 & .393 & $.003^{**}$
& $.034^{*}$ & $.002^{**}$ & $.014^{*}$ \\

Ease
& 6.19 (0.91) & 6.11 (1.04) & 6.36 (0.78)
& 1.04 & .029 & .595
& --- & --- & --- \\

Efficiency
& 4.39 (1.49) & 5.03 (1.45) & 5.64 (1.23)
& 15.97 & .443 & $.001^{**}$
& .121 & $.002^{**}$ & .088 \\

Clarity
& 5.39 (1.35) & 5.39 (1.62) & 5.94 (0.87)
& 3.22 & .089 & .400
& --- & --- & --- \\

Excitement
& 4.36 (1.89) & 5.72 (1.18) & 6.25 (0.85)
& 18.03 & .501 & $<.001^{***}$
& $.006^{**}$ & $.002^{**}$ & $.022^{*}$ \\

Interestingness
& 3.78 (2.28) & 5.81 (1.23) & 6.19 (0.94)
& 17.93 & .498 & $<.001^{***}$
& $.003^{**}$ & $.003^{**}$ & .069 \\

Inventiveness
& 3.50 (2.14) & 5.44 (1.28) & 6.19 (0.81)
& 18.75 & .521 & $<.001^{***}$
& $.003^{**}$ & $.003^{**}$ & $.004^{**}$ \\

Leading-edge quality
& 3.61 (2.37) & 5.75 (1.34) & 6.11 (0.96)
& 18.35 & .510 & $<.001^{***}$
& $.004^{**}$ & $.004^{**}$ & .087 \\
\bottomrule
\end{tabular}%
}
\Description{
Item-level UEQ-S ratings are compared across Baseline, w/o Trope Mapping, and SMI.
Significant differences across conditions are found for supportiveness, efficiency, excitement, interestingness, inventiveness, and leading-edge quality, whereas ease and clarity do not significantly differ. SMI generally receives the highest mean ratings across the significant items.
For supportiveness and excitement, all three pairwise comparisons are significant, with ratings increasing from Baseline to w/o Trope Mapping to SMI. For efficiency, only SMI is significantly higher than Baseline. For interestingness and leading-edge quality, both w/o Trope Mapping and SMI are significantly higher than Baseline, but do not significantly differ from each other.
For inventiveness, all three conditions significantly differ, again increasing from Baseline to w/o Trope Mapping to SMI. Values are reported as means with standard deviations; Friedman tests use Kendall's W as the effect size, with Holm-adjusted omnibus and pairwise p-values.
}

\begin{flushleft}
\footnotesize
\textit{Note. $^{*}p<.05$, $^{**}p<.01$, $^{***}p<.001$.}
\end{flushleft}
\end{table*}

\begin{table*}[!h]
\centering
\caption{Comparison of item-level NASA-TLX ratings across the three conditions: \textit{Baseline}, \textit{w/o Trope Mapping (w/o Map.)}, and \textit{SMI}.}
\label{tab:nasa_results}
\resizebox{\textwidth}{!}{%
\begin{tabular}{lccccccccc}
\toprule
\textbf{Item}
& \textbf{\textit{Baseline}} 
& \textbf{\textit{w/o Map.}} 
& \textbf{\textit{SMI}}
& \boldmath$\chi^2(2)$
& \textbf{Kendall's} \boldmath$W$
& \textbf{Omnibus} \boldmath$p_{\mathrm{Holm}}$
& \textbf{\textit{Baseline}--\textit{w/o Map.}}
& \textbf{\textit{Baseline}--\textit{SMI}}
& \textbf{\textit{w/o Map.}--\textit{SMI}} \\
& \multicolumn{3}{c}{$M$ ($SD$)}
& & & & \multicolumn{3}{c}{Pairwise $p_{\mathrm{Holm}}$} \\
\midrule
Mental Demand
& 2.94 (1.50) & 2.53 (1.08) & 2.08 (0.90)
& 8.81 & .245 & .061
& --- & --- & --- \\

Physical Demand
& 1.06 (0.16) & 2.17 (1.23) & 2.83 (1.34)
& 22.68 & .630 & $<.001^{***}$
& $.003^{**}$ & $.002^{**}$ & $.026^{*}$ \\

Temporal Demand
& 3.64 (1.38) & 3.81 (1.42) & 3.86 (1.60)
& 0.05 & .001 & .975
& --- & --- & --- \\

Performance (R)
& 2.89 (1.29) & 2.22 (1.24) & 1.89 (0.61)
& 8.52 & .237 & .061
& --- & --- & --- \\

Effort
& 2.31 (1.42) & 2.53 (1.14) & 2.39 (1.24)
& 3.84 & .107 & .441
& --- & --- & --- \\

Frustration
& 1.64 (1.19) & 1.56 (0.75) & 1.33 (0.57)
& 2.69 & .075 & .521
& --- & --- & --- \\
\bottomrule
\end{tabular}%
}
\Description{
Item-level NASA-TLX ratings are compared across Baseline, w/o Trope Mapping, and SMI.
After Holm adjustment, physical demand is the only workload dimension showing a significant difference across conditions. Physical demand increases from Baseline to w/o Trope Mapping to SMI, and all three pairwise comparisons are significant. Mental demand, temporal demand, reverse-coded performance, effort, and frustration do not significantly differ across conditions. Performance is reverse-coded so that higher values indicate greater workload. Values are reported as means with standard deviations; Friedman tests use Kendall's W as the effect size, with Holm-adjusted omnibus and pairwise p-values.
}

\begin{flushleft}
\footnotesize
\textit{Note. The performance item was reverse-coded so that higher scores indicate greater workload. $^{*}p<.05$, $^{**}p<.01$, $^{***}p<.001$.}
\end{flushleft}
\end{table*}

\newpage
\section{Interaction Plans Comparison}
We present example interaction plans produced by three human experts and our system in the expert study. The following examples are based on \textit{Us}, one of the ten stories used in the expert study.

\label{sec:interaction_plan_comparison}
\begin{framed}
\small
\colorbox{mygray}{\textbf{Expert A}}

\textbf{Interaction Type:} Observing the Unease \\
\textbf{Everyday Objects:} Teddy bear \\
\textbf{Trope-Embodied Actions:} Get close to a teddy bear. \\
\textbf{Metaphorical Objects:} Shake effect \\
\textbf{Environment Response:} When approached, the teddy bear's body trembles. \\
\textbf{Narrative Entry point:} The part where Adelaide feels anxious in the vacation house. Why: To metaphorically represent someone’s trauma as being projected onto the teddy bear, causing it to tremble.
\end{framed}

\begin{framed}
\small
\colorbox{mygray}{\textbf{Expert B}}

\textbf{Interaction Type:} Revealing What was Hidden \\
\textbf{Everyday Objects:} Teddy bear, Pillow \\
\textbf{Trope-Embodied Actions:} Lay the teddy bear. \\
\textbf{Metaphorical Objects:} Virtual pillow \\
\textbf{Environment Response:} A virtual pillow appears beside the teddy bear's head. \\
\textbf{Narrative Entry point:} “Adelaide kills her and returns to her family. However, it is later revealed that the person who has been living as Adelaide was actually a ‘Tethered’ who had been switched in childhood.” Why: To indicate that after Adelaide ‘dies,’ she becomes a different person.
\end{framed}

\begin{framed}
\small
\colorbox{mygray}{\textbf{Expert C}}

\textbf{Interaction Type:} Revealing What was Hidden \\
\textbf{Everyday Objects:} Candle \\
\textbf{Trope-Embodied Actions:} Light the candle. \\
\textbf{Metaphorical Objects:} Virtual text \\
\textbf{Environment Response:} As the candle melts, hidden virtual text is revealed. \\
\textbf{Narrative Entry point:} The secret of the protagonist’s identity is revealed only after their death. Why: To metaphorically represent the revelation of the protagonist’s hidden identity as the appearance of virtual text.
\end{framed}

\begin{framed}
\small
\colorbox{mygray}{\textbf{LLM--Generated}}

\textbf{Interaction Type:} Reinterpreting Meaning \\
\textbf{Everyday Objects:} Brush, Window \\
\textbf{Trope-Embodied Actions:} Sweep the window surface with a brush. \\
\textbf{Metaphorical Objects:} Red connecting line, inverted handprint \\
\textbf{Environment Response:} Red lines weave between handprints, spreading like a grid. \\
\textbf{Narrative Entry point:} Right after Adelaide senses the strangeness that the intruders are not merely an external threat but behave as if they are connected to the family. Why: Because this is the moment when the meaning shifts from “intruders with the same faces” to “beings bound by an unseen connection,” the rule that the more it is wiped, the more the connection structure becomes visible allows the core turning point of the story to be experienced briefly and clearly.
\end{framed}


\end{document}